\documentclass[a4paper,10pt,final,5p,times,twocolumn,number]{elsarticle}

\usepackage[T1]{fontenc}
\usepackage[utf8]{inputenc}
\usepackage{amsmath,amssymb,amsthm,mathtools,bm}
\usepackage{graphicx,booktabs,array,multirow,xcolor,float}
\usepackage{microtype}
\usepackage{tikz}
\usetikzlibrary{arrows.meta,positioning,calc}
\usepackage{algorithm,algpseudocode,capt-of,eurosym,url,etoolbox,xspace}
\biboptions{sort&compress}

\usepackage{stfloats}
\makeatletter
\def\fps@figure{tb}
\def\fps@table{tb}
\makeatother
\def\tsc#1{\csdef{#1}{\textsc{\lowercase{#1}}\xspace}}
\tsc{WGM}
\tsc{QE}

\makeatletter
\let\ps@pprintTitle\ps@plain
\makeatother
\usepackage[colorlinks=true,allcolors=blue!45!black,pdfusetitle=false]{hyperref}
\hypersetup{pdftitle={Multivariable Post-Training Robustness Inheritance Certification for Neural Network Controllers},pdfauthor={Sebastián Madrigal, Antonio Visioli, Orlando Arrieta, Ramon Vilanova}}

\begin{document}
\begin{frontmatter}
\title{Multivariable Post-Training Robustness Inheritance Certification for Neural Network Controllers}
\author[a]{Sebastián Madrigal\corref{cor1}}
\ead{sebastian.madrigal@uab.cat}
\author[b]{Antonio Visioli}
\author[a,c]{Orlando Arrieta}
\author[a]{Ramon Vilanova}
\cortext[cor1]{Corresponding author}
\address[a]{Universitat Autònoma de Barcelona, 08193 Bellaterra, Barcelona, Spain.}
\address[b]{University of Brescia, 25213, Brescia, Italy.}
\address[c]{University of Costa Rica, 11501-2060, San José, Costa Rica.}

\begin{abstract}
Neural network controllers can accurately reproduce the nominal closed-loop behavior of conventional controllers, yet behavioral imitation does not ensure preservation of the robustness properties of the original feedback system. This work develops a post-training framework for certifying multivariable robustness inheritance in neural network control. Extending a previously established single-loop formulation, input and output side multiloop balanced-disk robustness channels are derived for frozen local-affine neural controllers in general multiple-input multiple-output (MIMO) feedback systems. The resulting uncertainty representation is embedded in a norm-bounded full-block description, from which a teacher-referenced robustness-inheritance condition is obtained through an Integral Quadratic Constraint (IQC) formulation and an equivalent bounded-real Linear Matrix Inequality (LMI). The proposed certificate provides guaranteed input and output side inherited robustness margins without modifying the trained neural controller. The framework is evaluated on a nonlinear three-tank process using a structured MIMO teacher with decentralized regulation and dynamic decoupling. Component-level and complete neural-controller replacement are considered under batch supervised learning and enhanced scheduled sampling. The results show that controllers with closely matched nonlinear closed-loop behavior can exhibit markedly different levels of inherited multivariable robustness, highlighting the limitations of trajectory-level agreement as an indicator of robustness preservation.
\end{abstract}
\end{frontmatter}

\section{Introduction}\label{sec:introduction}

Neural network (NN) controllers have attracted increasing attention as flexible representations of feedback policies, particularly when an existing conventional controller can provide the data or supervisory information required for learning. In process-control applications, this perspective enables previously designed control knowledge to be reused across operating conditions, related processes, or controller implementations rather than learned entirely from scratch. Transfer-learning approaches have demonstrated this potential when moving from conventional controllers toward learned representations in wastewater-treatment applications, while subsequent work has addressed how the suitability of such transfers can be assessed before deployment \cite{pisa-2021,pisa-2023,comas-2025}. More generally, NN feedback policies have also been trained directly in closed-loop for large-scale process-control problems, illustrating their ability to approximate complex control mappings beyond simple single-loop settings \cite{turan-2024}.

Accurate approximation of a teacher control law, however, does not by itself ensure that the resulting autonomous closed-loop preserves the properties of the original feedback system. In particular, a controller trained predominantly on teacher-generated trajectories may encounter a different state distribution once its own actions are recursively applied. Scheduled-sampling strategies address this issue by progressively exposing the learned controller to self-induced trajectories during training, and have been investigated for artificial neural network implementations of proportional-integral-derivative (PID) control \cite{Pau2,Pau1}. This improves the behavioral relevance of the training distribution, but trajectory agreement and autonomous performance remain distinct from formal guarantees of closed-loop stability and robustness. Accordingly, considerable effort has been devoted to post-training analysis of NN-controlled systems. Stability and feasibility of NN approximations of existing controllers have been investigated through output-range analysis \cite{Karg-2020}, while mixed-integer programming (MIP) formulations have been developed to verify the stability of learned controllers relative to stabilizing baseline policies \cite{schwan-2023}. For controllers with piecewise-affine (PWA) neural representations, the induced structural properties of the closed-loop map can also be exploited to establish reliable stabilization conditions \cite{fabiani-2022}. These approaches highlight an important distinction between reproducing a control signal and verifying the feedback system generated by that approximation.

Quadratic-constraint techniques provide another major route for analyzing learned feedback systems. Closed-loop NN stability has been studied using quadratic constraints (QCs), yielding convex conditions for feedback interconnections containing neural mappings \cite{yin-2021}, while related semidefinite formulations have addressed robustness and safety verification \cite{fazlyab-2020}. Sector and QC-based approaches have also been developed for NN-controlled LTI and perturbed systems, including event-triggered implementations with LMI-based stability and performance guarantees \cite{de-souza-2023,de-souza-2023b}. Complementary induced-norm methods have been proposed for stability analysis of recurrent neural networks with ReLU activations \cite{ebihara-2021}. Robust-control arguments have further been used to certify NN approximations of nonlinear model-predictive controllers by relating approximation errors to closed-loop stability \cite{nguyen-2021}. More recent developments consider robust stability under interval-matrix uncertainty \cite{zhang-2025} and regional NN-controller guarantees \cite{la-bella-2025}, reflecting the broader challenge of combining learning with formal stability and robustness guarantees \cite{manchester-2026}.

A complementary research direction incorporates robustness requirements directly into controller learning. Lipschitz bounds have been used to train NNs with improved robustness properties \cite{Pauli-2021}, while closed-loop dissipativity constraints can be embedded into NN-controller synthesis through convex certification conditions \cite{junnarkar-dissipativity-2026}. Recent adversarial-training approaches similarly combine controller learning with certified robust-performance objectives \cite{junnarkar-adversarial-2026}. These methods are particularly attractive when robustness can be included explicitly during controller design. A different problem arises, however, when the NN controller has already been trained from an existing stabilizing controller and the objective is to determine, \emph{after training and without modifying the learned parameters}, how much of the original robustness remains. Robustness margins provide a natural means of addressing this question. Disk margins simultaneously characterize gain and phase variations and admit multiloop extensions in which several feedback channels are perturbed independently and concurrently \cite{seiler-2020}. Their relevance to learned control has recently been strengthened by robustness-oriented NN controller formulations that explicitly consider stability margins during controller synthesis \cite{Junnakar-2025}. From a post-training perspective, a recent single-input single-output (SISO) formulation introduced the concept of inherited disk-margin certification for local-affine NN controllers trained from PID control systems \cite{madrigal-2026}. There, the trained network is frozen at a prescribed operating condition, converted into a local linear time-invariant (LTI) realization, and certified through an Integral Quadratic Constraint (IQC) and Linear Matrix Inequality (LMI) condition derived from the discrete-time bounded-real lemma (BRL).

Extending this post-training certification principle from SISO to multiple-input multiple-output (MIMO) feedback systems is not immediate. In the multivariable setting, robustness must account for simultaneous perturbations acting across several channels, while the perturbation location determines both the dimension and ordering of the associated return-ratio matrix. In particular, plant-input and plant-output perturbations generally lead to distinct robustness assessments, even when they originate from the same nominal plant-controller interconnection. A multivariable extension of inherited disk-margin certification must therefore provide a unified treatment of these perturbation channels while preserving the post-training character of the original framework and its local-affine interpretation.

This work develops such an extension. The previously established single-loop post-training disk-margin certification framework is generalized to MIMO feedback systems by introducing input and output side multiloop balanced-disk robustness channels for frozen local-affine neural controllers. These channels are subsequently embedded in a norm-bounded uncertainty description, from which a teacher-referenced robustness-inheritance condition is derived through an IQC formulation and an equivalent LMI bounded-real condition. The resulting theorem provides certified input and output side inherited robustness margins without modifying the trained neural controller and independently of its particular internal architecture.

The proposed framework is then instantiated on a nonlinear controller-replacement case study to examine how the theoretical certificate behaves under different learning configurations. A structured MIMO teacher composed of a decentralized proportional-integral (PI) controller layer designed according to the Simple Internal Model Control (SIMC) tuning philosophy \cite{skogestad-2002} and a dynamic decoupling layer is considered. Two neural replacement scopes are evaluated: component-level replacement, in which the coordination dynamics remain explicitly implemented, and complete neural controller replacement, in which the composite multivariable control mapping is learned. Batch supervised learning (BL) and enhanced scheduled sampling (ESS) are considered for both replacement scopes, and the resulting controllers are evaluated on the nonlinear Sim3Tanks benchmark \cite{farias-2018}. This case study is used to assess nonlinear closed-loop behavior, the local representativeness of the frozen neural realizations, and the multivariable robustness inherited from the teacher.

\noindent The main contributions of this work are:
\begin{itemize}
    \item A multivariable extension of the post-training inherited disk-margin framework, deriving normalized robustness channels for simultaneous multiloop perturbations applied separately at the plant-input and plant-output sides of general MIMO neural-controlled systems.
    \item A teacher-referenced robustness-inheritance theorem and associated IQC/LMI certificate for frozen local-affine neural network controllers, providing guaranteed multivariable inherited robustness margins without modifying the trained neural controller.
    \item An application of the proposed framework to a nonlinear three-tank process, where component-level and complete neural-controller replacement under BL and ESS training are compared in terms of nonlinear behavior, local-affine representativeness, and certified multivariable robustness inheritance.
\end{itemize}
The rest of the paper is organized as follows: Section~\ref{sec:problem} formulates the MIMO robustness-inheritance problem, while Section~\ref{sec:certification} develops the IQC/LMI certification framework. Section~\ref{sec:Implementation} presents the nonlinear three-tank case study and neural-controller configurations. Section~\ref{sec:Results} discusses the results, and Section~\ref{sec:Conclusions} concludes the work.
\section{Problem Formulation}
\label{sec:problem}

This section formulates the post-training robustness-inheritance problem for a general MIMO feedback interconnection. Unlike the particular neural-controller replacement configurations considered later in the numerical study, the theoretical development does not impose a specific internal decomposition on either the teacher controller or the deployed neural controller. The formulation requires only a nominal MIMO plant, an internally stabilizing teacher controller defining the reference robustness level, and a trained neural controller admitting a well-defined local-affine realization around a prescribed operating regressor.

\subsection{General MIMO Feedback Configuration}
\label{subsec:mimo_configuration}

Let the nominal discrete-time plant admit the finite-dimensional state-space representation:
\begin{equation}
\begin{aligned}
x_{p,k+1} &= A_p x_{p,k} + B_p u_k\\
y_k &= C_p x_{p,k} + D_p u_k
\end{aligned}
\label{eq:mimo_plant_ss}
\end{equation}
where $x_{p,k}\in\mathbb{R}^{n_p}$ denotes the plant state, $u_k\in\mathbb{R}^{m}$ is the manipulated variable, and $y_k\in\mathbb{R}^{p}$ is the measured output. The corresponding transfer matrix is denoted by:
\begin{equation}
G(z)\in\mathbb{R}(z)^{p\times m}
\label{eq:mimo_plant_tf}
\end{equation}
Let $r_k\in\mathbb{R}^{p}$ denote the reference signal and define the tracking error as:
\begin{equation}
e_k=r_k-y_k
\label{eq:tracking_error_general}
\end{equation}
All feedback interconnections considered throughout the theoretical development are assumed to be well posed. The teacher controller is represented by the proper transfer matrix:
\begin{equation}
K_T(z)\in\mathbb{R}(z)^{m\times p}
\label{eq:general_teacher_controller}
\end{equation}
and is assumed to internally stabilize the nominal plant. No particular internal decomposition of $K_T(z)$ is required. From the perspective of the post-training analysis, the teacher establishes the reference robustness level against which the trained neural controller is assessed. When the neural controller is obtained through imitation learning, the teacher may additionally provide the closed-loop behavior used during training, however, the certification framework developed below does not depend on the particular training procedure used to obtain the neural controller.

\subsubsection{Multiloop Disk Margins}
\label{subsubsec:mimo_disk_margins}

\begin{figure*}[!t]
    \centering
    \includegraphics[width=0.76\textwidth]{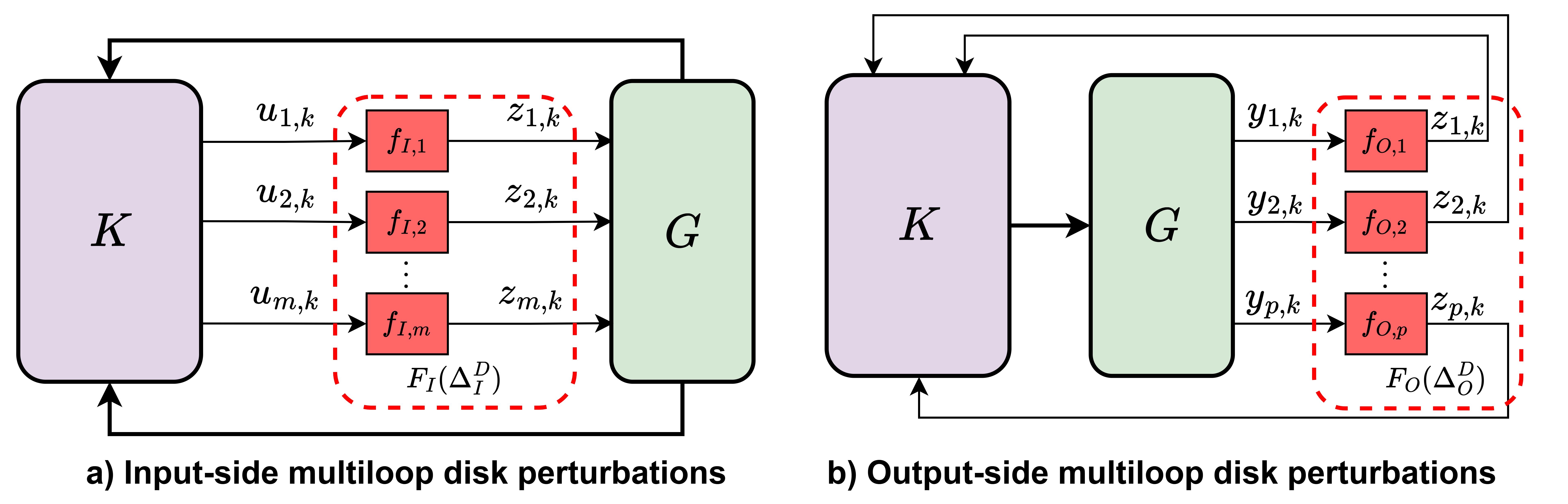}
    \caption{Input and output side multiloop disk-margin perturbation configurations considered in the MIMO robustness formulation.}
    \label{fig:mimo_disk_channels}
\end{figure*}

In multivariable feedback systems, robustness assessments based on perturbing one loop at a time may fail to capture destabilizing combinations arising from simultaneous variations across multiple feedback channels. Multiloop disk margins provide a more appropriate robustness measure by allowing selected channels to undergo independent and concurrent gain-phase perturbations within a common disk family \cite{seiler-2020}. Consider the generalized disk transformation:
\begin{equation}
f(\delta;\sigma) = \frac{2+(1-\sigma)\delta} {2-(1+\sigma)\delta}, \qquad |\delta|<\alpha
\label{eq:general_disk_mapping}
\end{equation}
where $\alpha>0$ denotes the disk radius and $\sigma\in\mathbb{R}$ is the skew parameter. The nominal feedback configuration is recovered for $\delta=0$, since $f(0;\sigma)=1$. The skew parameter $\sigma$ determines the asymmetry of the admissible gain variations, whereas $\alpha$ controls the size of the associated gain-phase uncertainty region. This work considers balanced disk margins, corresponding to $\sigma=0$, for which
\begin{equation}
f(\delta) = \frac{2+\delta}{2-\delta}, \qquad |\delta|<\alpha
\label{eq:balanced_disk_mapping}
\end{equation}
For a general MIMO controller $K(z)$, interconnected with $G(z)$, the perturbation location determines both the dimension and ordering of the corresponding return-ratio matrix. Let $q\in\{I,O\}$ denote the plant-input and plant-output perturbation sides, respectively, and define:
\begin{equation}
n_I=m \qquad n_O=p
\label{eq:disk_channel_dimensions}
\end{equation}
The simultaneous disk perturbations acting on side $q$ are represented by:
\begin{equation}
\Delta_q^{\mathrm{D}} = \operatorname{diag} \left( \delta_{q,1}, \ldots, \delta_{q,n_q} \right), \qquad |\delta_{q,i}|<\alpha
\label{eq:multiloop_diagonal_uncertainty}
\end{equation}
and induce the diagonal multiplicative factor
\begin{equation}
F_q\left(\Delta_q^{\mathrm{D}}\right) = \left( I_{n_q} + \frac{1}{2}\Delta_q^{\mathrm{D}} \right) \left( I_{n_q} - \frac{1}{2}\Delta_q^{\mathrm{D}} \right)^{-1}
\label{eq:mimo_balanced_disk_factor}
\end{equation}
Equivalently,
\begin{equation}
F_q = \operatorname{diag} \left( f(\delta_{q,1}), \ldots, f(\delta_{q,n_q}) \right)
\label{eq:mimo_balanced_disk_factor_diag}
\end{equation}
Thus, all perturbed channels belong to the same balanced disk family, while the individual complex perturbations $\delta_{q,i}$ may vary independently and simultaneously. The resulting margin therefore captures genuinely multivariable perturbation combinations rather than repeated single-loop variations. The two perturbation locations considered throughout the theoretical development are illustrated in Fig.~\ref{fig:mimo_disk_channels}. For plant-input perturbations, $F_I$ acts on the $m$ manipulated-variable channels between the controller and the plant. Breaking the loop at this interface yields the input-side return-ratio matrix:
\begin{equation}
L_I(z) = K(z)G(z) \in \mathbb{R}(z)^{m\times m}
\label{eq:input_return_ratio}
\end{equation}
Conversely, when the perturbations are introduced at the $p$ measured-output channels, the corresponding output-side return-ratio matrix is:
\begin{equation}
L_O(z) = G(z)K(z) \in \mathbb{R}(z)^{p\times p}
\label{eq:output_return_ratio}
\end{equation}
Although $L_I$ and $L_O$ originate from the same nominal plant-controller interconnection, they correspond to perturbations applied at different multivariable channels and therefore define distinct robustness assessments.
For a given controller $K$, the input-side multiloop disk margin $\alpha_{I,K}^{\mathrm{DM}}$ is defined as the largest balanced disk radius $\alpha$ for which the input-perturbed feedback interconnection remains well posed and internally stable for every admissible combination of the perturbations in \eqref{eq:multiloop_diagonal_uncertainty}. Analogously, $\alpha_{O,K}^{\mathrm{DM}}$ denotes the largest radius preserving internal stability for all admissible perturbations introduced at the plant-output channels. Define the admissible perturbation set:
\begin{equation}
\mathbb{D}_q(\alpha) = \left\{ \Delta_q^{\mathrm{D}}: \max_i |\delta_{q,i}|<\alpha \right\}, \qquad q\in\{I,O\}
\label{eq:admissible_multiloop_set}
\end{equation}
The multiloop disk margin associated with controller $K$ and perturbation side $q$ is then defined as:
\begin{equation}
\small \alpha_{q,K}^{\mathrm{DM}} = \sup \left\{ \alpha>0: \mathcal{C}_q(G,K) \text{ is stable } \forall\, \Delta_q^{\mathrm{D}} \in \mathbb{D}_q(\alpha) \right\}
\label{eq:multiloop_disk_margin_definition}
\end{equation}
where $\mathcal{C}_q(G,K)$ denotes the corresponding feedback interconnection in Fig.~\ref{fig:mimo_disk_channels}, including the multiplicative factor $F_q(\Delta_q^{\mathrm{D}})$ at perturbation side $q$.

\subsection{Neural Network Controller}
\label{subsec:local_affine_replacement}

Let $K_N$ denote the trained neural controller. Although the underlying neural mapping may be implemented using a feedforward neural network, the resulting controller will be dynamic because its regressor contains causal information from the closed-loop trajectory. The formulation below is independent of the particular regressor employed during training. Let the neural mapping be written as:
\begin{equation}
\eta_{N,k} = N(\xi_{N,k};\theta_N)
\label{eq:general_neural_mapping}
\end{equation}
where $\xi_{N,k}\in\mathbb{R}^{n_\xi}$ denotes the causal controller regressor, $\eta_{N,k}\in\mathbb{R}^{m}$ denotes the neural output, and $\theta_N$ contains the trained network parameters. The associated regressor is assumed to admit a finite-dimensional dynamic realization of the form:
\begin{equation}
\begin{aligned}
x_{R,k+1} &= A_Rx_{R,k} + B_Re_k + E_R\eta_{N,k}\\
\xi_{N,k} &= C_Rx_{R,k} + D_Re_k
\end{aligned}
\label{eq:general_regressor_realization}
\end{equation}
where $x_{R,k}\in\mathbb{R}^{n_R}$ collects the controller-side memory states. Representation \eqref{eq:general_regressor_realization} encompasses, among others, finite histories of tracking errors, accumulated-error states, and previously generated controller actions. Let $\xi_N^\star$ denote a prescribed operating regressor and define the corresponding neural output as:
\begin{equation}
\eta_N^\star = N(\xi_N^\star;\theta_N)
\label{eq:nominal_neural_output}
\end{equation}
For a feedforward neural network with piecewise-affine activation functions (ReLU or LeakyReLU, i.e.), assume that $\xi_N^\star$ does not lie on an activation boundary. Freezing the activation pattern at $\xi_N^\star$ yields the Jacobian
\begin{equation}
J_N^\star = \left. \frac{\partial N(\xi_N;\theta_N)} {\partial \xi_N} \right|_{\xi_N=\xi_N^\star}
\label{eq:frozen_neural_jacobian}
\end{equation}
Within the corresponding activation region, the neural mapping is exactly affine. Introducing the deviation variables:
\begin{equation}
\widetilde{\xi}_{N,k} = \xi_{N,k}-\xi_N^\star \qquad \widetilde{\eta}_{N,k} = \eta_{N,k}-\eta_N^\star
\label{eq:local_affine_deviation_variables}
\end{equation}
the neural mapping admits the exact local representation
\begin{equation}
\widetilde{\eta}_{N,k} = J_N^\star \widetilde{\xi}_{N,k}
\label{eq:frozen_local_map}
\end{equation}
Importantly, \eqref{eq:frozen_local_map} does not require the neural output to vanish at the nominal regressor. The affine offset is removed consistently by expressing the controller dynamics in deviation coordinates about the corresponding operating condition. For the piecewise-affine neural architectures considered here, the frozen realization is associated with the activation cell:
\begin{equation}
\mathcal{R}_N(\xi_N^\star) = \left\{ \xi_N: v_{\ell,i}(\xi_N) v_{\ell,i}(\xi_N^\star)>0, \quad \forall\,\ell,i \right\}
\label{eq:activation_cell}
\end{equation}
where $v_{\ell,i}$ denotes the pre-activation of neuron $i$ in hidden layer $\ell$. Thus, the activation state and corresponding local slopes remain unchanged for all $\xi_N\in\mathcal{R}_N(\xi_N^\star)$. Let $x_R^\star$ and $e^\star$ denote the controller memory state and tracking error associated with the prescribed operating condition, and define
\begin{equation}
\widetilde{x}_{R,k} = x_{R,k}-x_R^\star, \qquad \widetilde{e}_k = e_k-e^\star
\label{eq:controller_deviation_variables}
\end{equation}
Expressing \eqref{eq:general_regressor_realization} in deviation coordinates and substituting \eqref{eq:frozen_local_map} yields the finite-dimensional LTI realization
\begin{equation}
N_0: \left\{
\begin{aligned}
\widetilde{x}_{R,k+1} &= A_N\widetilde{x}_{R,k} + B_N\widetilde{e}_k\\
\widetilde{\eta}_{N,k} &= C_N\widetilde{x}_{R,k} + D_N\widetilde{e}_k
\end{aligned}
\right.
\label{eq:general_local_affine_controller}
\end{equation}
where
\begin{align}
A_N &= A_R+E_RJ_N^\star C_R
\label{eq:AN_general}\\
B_N &= B_R+E_RJ_N^\star D_R
\label{eq:BN_general}\\
C_N &= J_N^\star C_R
\label{eq:CN_general}\\
D_N &= J_N^\star D_R
\label{eq:DN_general}
\end{align}
Thus, freezing the neural activation slopes converts the nonlinear dynamic controller induced by the regressor-network interconnection into an LTI realization about the selected operating regressor. The deployed neural controller may additionally contain known finite-dimensional linear dynamics interconnected with the neural mapping. When such dynamics are present, they are retained exactly and interconnected with $N_0$ to form the complete frozen controller. The resulting local-affine controller is denoted by
\begin{equation}
K_{N,0}(z) \in \mathbb{R}(z)^{m\times p}
\label{eq:general_frozen_neural_controller}
\end{equation}
Consequently, the post-training robustness analysis depends only on the total frozen controller $K_{N,0}(z)$ and does not require a particular internal neural-controller architecture. Controllers in which the complete control mapping is learned and controllers in which the neural mapping is combined with fixed linear dynamics are therefore accommodated within the same theoretical description. The distinction between the deployed and certified controllers is essential. The controller $K_N$ operates using its complete nonlinear neural mapping, whereas the robustness analysis developed in Section~\ref{sec:certification} is performed on the frozen local-affine realization $K_{N,0}$. The resulting certificate is therefore local with respect to the selected operating regressor and its associated neural activation pattern.

\subsection{Robustness Inheritance Problem}
\label{subsec:robustness_inheritance_problem}
The post-training objective is to determine how much of the multivariable robustness provided by the teacher-controlled system remains guaranteed for the frozen local-affine neural controller. Applying \eqref{eq:multiloop_disk_margin_definition} to the teacher controller $K_T$ defines the reference margins
\begin{equation}
\alpha_{I,T}^{\mathrm{DM}}, \qquad \alpha_{O,T}^{\mathrm{DM}}
\label{eq:teacher_mimo_disk_margins}
\end{equation}
which denote, respectively, the balanced input and output side multiloop disk margins of the teacher-controlled system. These quantities define the reference robustness levels against which the post-training neural controller is assessed. Applying the same definition to the frozen neural controller $K_{N,0}$ gives:
\begin{equation}
\alpha_{I,N}^{\mathrm{DM}}, \qquad \alpha_{O,N}^{\mathrm{DM}}
\label{eq:neural_mimo_disk_margins}
\end{equation}
which denote the corresponding direct input- and output-side multiloop disk margins of the local-affine neural control system. For either perturbation side $q\in\{I,O\}$, the teacher-referenced direct robustness ratio is defined as:
\begin{equation}
\rho_{q,N}^{\mathrm{DM}} = \frac{\alpha_{q,N}^{\mathrm{DM}}} {\alpha_{q,T}^{\mathrm{DM}}}, \qquad q\in\{I,O\}
\label{eq:teacher_referenced_direct_ratios}
\end{equation}
A ratio below unity indicates that the frozen neural controller exhibits a smaller direct robustness radius than the teacher under the corresponding perturbation description, whereas a value of unity represents exact preservation of the teacher margin. Values greater than unity are also possible and indicate that the local-affine neural controller possesses a larger direct robustness radius than the teacher. Consequently, $\rho_{q,N}^{\mathrm{DM}}$ is interpreted as a teacher-referenced robustness ratio rather than, in general, as an inherited fraction. The certification objective pursued in this work is more restrictive. Rather than merely evaluating the direct multiloop disk margin of $K_{N,0}$, the goal is to determine a radius $\alpha_{q,N}^{\mathrm{LMI}}$ that is guaranteed by a post-training robustness certificate and explicitly referenced to the corresponding teacher margin. The certified radius is constrained by:
\begin{equation}
0 \leq \alpha_{q,N}^{\mathrm{LMI}} \leq \alpha_{q,T}^{\mathrm{DM}}, \qquad q\in\{I,O\}
\label{eq:certified_radius_interval}
\end{equation}
such that the associated inherited robustness fraction
\begin{equation}
\rho_{q,N}^{\mathrm{LMI}} = \frac{\alpha_{q,N}^{\mathrm{LMI}}} {\alpha_{q,T}^{\mathrm{DM}}}, \qquad q\in\{I,O\}
\label{eq:certified_inherited_fraction}
\end{equation}
satisfies
\begin{equation}
0 \leq \rho_{q,N}^{\mathrm{LMI}} \leq 1
\label{eq:certified_fraction_bounds}
\end{equation}
The resulting post-training robustness-inheritance problem can therefore be stated as follows.

\medskip
\noindent
\textbf{Problem 1 (Multivariable neural-controller robustness inheritance):}
Consider a nominal MIMO plant $G(z)\in\mathbb{R}(z)^{p\times m}$, an internally stabilizing teacher controller $K_T(z)\in\mathbb{R}(z)^{m\times p}$, and a trained neural controller admitting a well-defined frozen local-affine realization $K_{N,0}(z)\in\mathbb{R}(z)^{m\times p}$ about a prescribed operating regressor. The post-training certification problem is to determine input and output side margins $\alpha_{I,N}^{\mathrm{LMI}}$ and $\alpha_{O,N}^{\mathrm{LMI}}$ satisfying the requirements:
\begin{enumerate}
    \item Provide a post-training robustness certificate without modifying the parameters of the trained neural controller.

    \item Guarantee robustness of the frozen local-affine neural closed-loop with respect to the corresponding multivariable input and output side perturbation descriptions.

    \item Quantify the guaranteed robustness relative to the corresponding teacher multiloop disk margins through the inherited fractions $\rho_{I,N}^{\mathrm{LMI}}$ and $\rho_{O,N}^{\mathrm{LMI}}$.
\end{enumerate}
The direct multiloop disk margins in \eqref{eq:teacher_referenced_direct_ratios} provide the natural post-training benchmarks for robustness inheritance. The certification problem is subsequently recast through input and output side normalized robustness channels, from which the IQC/LMI condition developed in Section~\ref{sec:certification} provides the certified inherited margins in \eqref{eq:certified_radius_interval}.

\section{Multivariable Robustness Inheritance}
\label{sec:certification}

The direct multiloop disk margins introduced in Section~\ref{subsubsec:mimo_disk_margins} provide natural robustness benchmarks for both the teacher-controlled system and the frozen local-affine neural controller. The objective of this section is to establish a post-training certificate that quantifies how much of the teacher robustness remains guaranteed for the local-affine neural closed-loop. The proposed construction extends the single-loop local-affine disk-margin channel and certification result introduced in \cite{madrigal-2026}. The scalar formulation is recovered as the special case of a single perturbation channel, whereas the development below accommodates vector-valued perturbations acting simultaneously at either the plant-input or plant-output side of a general MIMO feedback interconnection.

\subsection{Balanced-Disk Robustness Channels}
\label{subsec:balanced_disk_channels}

Consider the frozen local-affine neural controller $K_{N,0}(z)\in\mathbb{R}(z)^{m\times p}$ constructed according to Section~\ref{subsec:local_affine_replacement}. For the two multivariable perturbation locations introduced in Fig.~\ref{fig:mimo_disk_channels}, define the local-affine return-ratio matrices:
\begin{equation} 
\begin{aligned} 
L_{I,N}(z) &= K_{N,0}(z)G(z) \in \mathbb{R}(z)^{m\times m}\\ 
L_{O,N}(z) &= G(z)K_{N,0}(z) \in \mathbb{R}(z)^{p\times p} \end{aligned} \label{eq:local_affine_return_ratios} \end{equation}
As in Section~\ref{subsubsec:mimo_disk_margins}, let $q\in\{I,O\}$ denote the perturbation side, with $n_I=m$ and $n_O=p$. The corresponding sensitivity and complementary sensitivity matrices are:
\begin{equation} 
\begin{aligned} 
S_{q,N}(z) &= \left( I_{n_q}+L_{q,N}(z) \right)^{-1}\\ 
T_{q,N}(z) &= L_{q,N}(z) \left( I_{n_q}+L_{q,N}(z) \right)^{-1} \end{aligned} \label{eq:mimo_sensitivity_functions} \end{equation}
Since $L_{q,N}$ commutes with any rational function of itself,
\begin{equation} 
S_{q,N}(z)+T_{q,N}(z)=I_{n_q} \label{eq:mimo_sensitivity_identity} \end{equation}
To construct the normalized robustness channel used for certification, consider the balanced multiplicative perturbation introduced in \eqref{eq:mimo_balanced_disk_factor}:
\begin{equation} F_q\left(\Delta_q^{\mathrm{D}}\right) = \left( I_{n_q} + \frac{1}{2}\Delta_q^{\mathrm{D}} \right) \left( I_{n_q} - \frac{1}{2}\Delta_q^{\mathrm{D}} \right)^{-1} 
\end{equation}
At either loop-breaking location in Fig.~\ref{fig:mimo_disk_channels}, the perturbed return difference is:
\begin{equation} 
I_{n_q} + F_q\left(\Delta_q^{\mathrm{D}}\right)L_{q,N}
\label{eq:perturbed_return_difference} \end{equation}
Premultiplying by $I_{n_q}-\frac{1}{2}\Delta_q^{\mathrm{D}}$ yields
\begin{align} 
& \left( I_{n_q} - \frac{1}{2}\Delta_q^{\mathrm{D}} \right) \left( I_{n_q} + F_q\left(\Delta_q^{\mathrm{D}}\right)L_{q,N} \right) \nonumber\\ 
&\quad = I_{n_q} + L_{q,N} + \frac{1}{2} \Delta_q^{\mathrm{D}} \left( L_{q,N}-I_{n_q} \right) \label{eq:disk_return_difference_intermediate} 
\end{align}
Using \eqref{eq:mimo_sensitivity_functions}, the right-hand side admits the factorization
\begin{equation} 
\left[ I_{n_q} - \Delta_q^{\mathrm{D}} G_{q,N}^{\mathrm{DM0}}(z) \right] \left( I_{n_q} + L_{q,N}(z) \right) 
\label{eq:disk_return_difference_factorization} \end{equation}
where
\begin{equation} 
\boxed{ G_{q,N}^{\mathrm{DM0}}(z) = \frac{ S_{q,N}(z)-T_{q,N}(z) }{2} = S_{q,N}(z) - \frac{1}{2}I_{n_q} } \label{eq:mimo_dm0_channel} 
\end{equation}
defines the normalized balanced-disk robustness channel associated with perturbation side $q$. The corresponding input and output side channels are therefore:
\begin{equation} 
\begin{aligned} 
G_{I,N}^{\mathrm{DM0}}(z) &= \frac{ S_{I,N}(z)-T_{I,N}(z) }{2} \in \mathbb{R}(z)^{m\times m}\\ 
G_{O,N}^{\mathrm{DM0}}(z) &= \frac{ S_{O,N}(z)-T_{O,N}(z) }{2} \in \mathbb{R}(z)^{p\times p} 
\end{aligned} 
\label{eq:input_output_dm0_channels} \end{equation}
Under nominal internal stability, $I_{n_q}+L_{q,N}$ is nonsingular on the stability boundary. For every admissible perturbation for which $F_q(\Delta_q^{\mathrm{D}})$ is well posed, \eqref{eq:disk_return_difference_factorization} therefore isolates the uncertainty-dependent factor:
\begin{equation} 
I_{n_q} - \Delta_q^{\mathrm{D}} G_{q,N}^{\mathrm{DM0}} 
\label{eq:normalized_disk_feedback_factor} \end{equation}
Accordingly, the balanced-disk robustness problem can be represented as a normalized feedback interconnection in which $G_{q,N}^{\mathrm{DM0}}$ maps the uncertainty output to its input and $\Delta_q^{\mathrm{D}}$ closes the loop. This representation provides the basis for the post-training certificate developed next.
\subsection{IQC and Bounded-Real LMI Formulation}
\label{subsec:iqc_brl_formulation}

The direct multiloop disk margin $\alpha_{q,N}^{\mathrm{DM}}$ defined in Section~\ref{subsubsec:mimo_disk_margins} explicitly preserves the diagonal perturbation structure $\Delta_q^{\mathrm{D}}$. For certification, the normalized channel in \eqref{eq:mimo_dm0_channel} is instead tested against the broader class of norm-bounded causal full-block uncertainties. This relaxation deliberately sacrifices some structural information in exchange for a convex robustness certificate.  In particular, the diagonal perturbation class is contained in the full-block class because:
\begin{equation} 
\left\| \Delta_q^{\mathrm{D}} \right\|_2 = \max_i |\delta_{q,i}| 
\label{eq:diagonal_uncertainty_norm} \end{equation}
Let $\alpha_{q,N}^{\star}$ denote a candidate teacher-bounded robustness radius
\begin{equation} 
\alpha_{q,N}^{\star} \in \left( 0, \alpha_{q,T}^{\mathrm{DM}} \right], \qquad q\in\{I,O\} 
\label{eq:candidate_certification_radius} \end{equation}
The upper bound imposed by $\alpha_{q,T}^{\mathrm{DM}}$ is used exclusively to quantify robustness inheritance relative to the teacher and does not represent an intrinsic limitation on the robustness of the neural closed-loop. The normalized uncertainty interconnection is written as:
\begin{equation} 
w_{q,k} = \Delta_q^{\mathrm{FB}}(v_{q,k}), \qquad \left\| \Delta_q^{\mathrm{FB}} \right\|_{2\rightarrow2} \leq \alpha_{q,N}^{\star} 
\label{eq:full_block_uncertainty} \end{equation}
where $\Delta_q^{\mathrm{FB}}:\ell_2^{n_q}\rightarrow\ell_2^{n_q}$ is a causal full-block operator and $\|\cdot\|_{2\rightarrow2}$ denotes its induced $\ell_2$ gain. The uncertainty bound in \eqref{eq:full_block_uncertainty} satisfies the hard IQC
\begin{equation} 
\sum_{k=0}^{N} 
\begin{bmatrix} 
v_{q,k}\\ w_{q,k} 
\end{bmatrix}^{\top} \Pi_q(\alpha_{q,N}^{\star}) 
\begin{bmatrix} 
v_{q,k}\\ w_{q,k} 
\end{bmatrix} \geq 0, \quad \forall N\geq0 
\label{eq:mimo_hard_iqc} 
\end{equation}
with multiplier
\begin{equation} \Pi_q(\alpha_{q,N}^{\star}) = \begin{bmatrix} (\alpha_{q,N}^{\star})^2I_{n_q} & 0\\ 0 & -I_{n_q} 
\end{bmatrix} 
\label{eq:mimo_iqc_multiplier} \end{equation}
Indeed, \eqref{eq:mimo_hard_iqc} states that the accumulated energy of the uncertainty output cannot exceed $(\alpha_{q,N}^{\star})^2$ times that of its input \cite{Junnakar-2025}. Let a stable state-space realization of the normalized robustness channel be:
\begin{equation} 
G_{q,N}^{\mathrm{DM0}}: \left\{ \begin{aligned} 
x_{q,k+1} &= A_qx_{q,k}+B_qw_{q,k}\\ v_{q,k} &= C_qx_{q,k}+D_qw_{q,k} \end{aligned} \right. 
\label{eq:mimo_dm0_ss} 
\end{equation}
where $x_{q,k}\in\mathbb{R}^{n_{g,q}}$ denotes the robustness-channel state and $v_{q,k},w_{q,k}\in\mathbb{R}^{n_q}$ are the signals of the normalized uncertainty interconnection. For a fixed candidate radius $\alpha_{q,N}^{\star}$, define
\begin{equation} 
\gamma_q^{\star} = \frac{1}{\alpha_{q,N}^{\star}} 
\label{eq:gamma_candidate} 
\end{equation}
Robust stability of the feedback interconnection in \eqref{eq:full_block_uncertainty} is guaranteed if the stable robustness channel satisfies:
\begin{equation} 
\left\| G_{q,N}^{\mathrm{DM0}} \right\|_{\infty} < \gamma_q^{\star} 
\label{eq:mimo_induced_gain_condition} 
\end{equation}
By the discrete-time bounded-real lemma \cite{boyd-1994}, condition \eqref{eq:mimo_induced_gain_condition} holds if there exists $X_q=X_q^{\top}\succ0$ such that:
\begin{equation} 
\begin{bmatrix} 
\Phi_{11,q} & \Phi_{12,q} & C_q^{\top}\\ \Phi_{12,q}^{\top} & \Phi_{22,q} & D_q^{\top}\\ C_q & D_q & -I_{n_q} 
\end{bmatrix} \prec0 
\label{eq:mimo_brl_lmi} 
\end{equation}
where
\begin{equation} 
\begin{aligned} 
\Phi_{11,q} &= A_q^{\top}X_qA_q-X_q\\ \Phi_{12,q} &= A_q^{\top}X_qB_q\\ \Phi_{22,q} &= B_q^{\top}X_qB_q - (\gamma_q^{\star})^2I_{n_q} 
\end{aligned} 
\label{eq:mimo_brl_blocks} 
\end{equation}
For fixed $\alpha_{q,N}^{\star}$, and hence fixed $\gamma_q^{\star}$, \eqref{eq:mimo_brl_lmi} is an LMI in the decision variable $X_q$. The connection with the IQC representation follows directly from the Schur complement. In particular, \eqref{eq:mimo_brl_lmi} is equivalent to:
\begin{equation} 
\begin{bmatrix} 
\Theta_{11,q} & \Theta_{12,q}\\ \Theta_{12,q}^{\top} & \Theta_{22,q} 
\end{bmatrix} \prec0 
\label{eq:mimo_brl_schur} 
\end{equation}
with
\begin{equation} 
\begin{aligned} 
\Theta_{11,q} &= \Phi_{11,q} + C_q^{\top}C_q\\ \Theta_{12,q} &= \Phi_{12,q} + C_q^{\top}D_q\\ \Theta_{22,q} &= \Phi_{22,q} + D_q^{\top}D_q 
\end{aligned} 
\label{eq:mimo_schur_blocks} 
\end{equation}
Defining
\begin{equation} 
P_q = (\alpha_{q,N}^{\star})^2X_q 
\label{eq:mimo_P_scaling} 
\end{equation}
and using $\gamma_q^{\star}=1/\alpha_{q,N}^{\star}$ yields the equivalent IQC-form condition:
\begin{equation} 
\begin{bmatrix} 
\Psi_{11,q} & \Psi_{12,q}\\ \Psi_{12,q}^{\top} & \Psi_{22,q} 
\end{bmatrix} \prec0 
\label{eq:mimo_iqc_lmi} 
\end{equation}
where
\begin{equation} 
\begin{aligned} 
\Psi_{11,q} &= A_q^{\top}P_qA_q - P_q + (\alpha_{q,N}^{\star})^2 C_q^{\top}C_q\\ \Psi_{12,q} &= A_q^{\top}P_qB_q + (\alpha_{q,N}^{\star})^2 C_q^{\top}D_q\\ \Psi_{22,q} &= B_q^{\top}P_qB_q + (\alpha_{q,N}^{\star})^2 D_q^{\top}D_q - I_{n_q} 
\end{aligned} 
\label{eq:mimo_iqc_blocks} 
\end{equation}
Hence, for the norm-bounded multiplier in \eqref{eq:mimo_iqc_multiplier}, the IQC and discrete-time bounded-real formulations characterize the same induced-gain condition. The representation \eqref{eq:mimo_brl_lmi} is adopted throughout the remainder of this work.

\subsection{MIMO Robustness Inheritance Theorem}
\label{subsec:mimo_inheritance_theorem}

Let $\xi_N^\star$ denote the prescribed operating regressor at which the trained neural controller is frozen according to Section~\ref{subsec:local_affine_replacement}. The following assumptions define the scope of the post-training certification result:
\begin{enumerate}
\item[(A1)] The nominal plant $G(z)\in\mathbb{R}(z)^{p\times m}$ and the frozen neural controller $K_{N,0}(z)\in\mathbb{R}(z)^{m\times p}$ are finite-dimensional discrete-time LTI systems, and their nominal feedback interconnection is well posed and internally stable.
\item[(A2)] The controller $K_{N,0}$ is the complete frozen local-affine realization constructed at the prescribed operating regressor $\xi_N^\star$ according to Section~\ref{subsec:local_affine_replacement}, including any fixed finite-dimensional linear dynamics retained in the deployed controller. The corresponding neural activation pattern is well defined at $\xi_N^\star$, i.e., no activation unit lies exactly on a nondifferentiable activation boundary.
\item[(A3)] For each $q\in\{I,O\}$, the normalized balanced-disk robustness channel $G_{q,N}^{\mathrm{DM0}}$ in \eqref{eq:mimo_dm0_channel} admits a stable state-space realization $(A_q,B_q,C_q,D_q)$ of the form \eqref{eq:mimo_dm0_ss}.
\item[(A4)] For every causal operator $\Delta_q^{\mathrm{FB}}$ satisfying \[ \left\| \Delta_q^{\mathrm{FB}} \right\|_{2\rightarrow2} \leq \alpha_{q,N}^{\star} \] the interconnection with $G_{q,N}^{\mathrm{DM0}}$ is well posed.
\item[(A5)] The induced-gain argument is evaluated from zero initial robustness-channel state, $x_{q,0}=0$, for uncertainty signals in $\ell_2$.
\end{enumerate}

\medskip
\noindent
\textit{\textbf{Theorem 1 (Post-training MIMO robustness-inheritance certificate).}} Fix $q\in\{I,O\}$ and let:
\begin{equation} 
\alpha_{q,N}^{\star} \in \left( 0, \alpha_{q,T}^{\mathrm{DM}} \right] 
\label{eq:theorem_candidate_interval} 
\end{equation}
Under assumptions \textup{(A1)--(A5)}, suppose that there exists a symmetric matrix $X_q=X_q^{\top}\succ0$ satisfying \eqref{eq:mimo_brl_lmi} with $\gamma_q^{\star}=1/\alpha_{q,N}^{\star}$. Then,
\begin{equation} 
\left\| G_{q,N}^{\mathrm{DM0}} \right\|_{\infty} < \frac{1}{\alpha_{q,N}^{\star}} 
\label{eq:theorem_induced_gain} 
\end{equation}
and the normalized feedback interconnection is finite-gain $\ell_2$ stable for every causal uncertainty satisfying:
\begin{equation} 
\left\| \Delta_q^{\mathrm{FB}} \right\|_{2\rightarrow2} \leq \alpha_{q,N}^{\star} 
\label{eq:theorem_uncertainty_bound} 
\end{equation}
Furthermore, every diagonal balanced-disk perturbation $\Delta_q^{\mathrm{D}}\in\mathbb{D}_q(\alpha_{q,N}^{\star})$ belongs to this full-block uncertainty class. Hence, by the factorization in \eqref{eq:disk_return_difference_factorization}, the corresponding disk-perturbed feedback interconnection is internally stable for all $\Delta_q^{\mathrm{D}} \in \mathbb{D}_q(\alpha_{q,N}^{\star})$. Consequently, $\alpha_{q,N}^{\star}$ is a certified teacher-bounded inherited robustness margin for the frozen local-affine neural controller at perturbation side $q$.

\medskip
\noindent
\textit{\textbf{Proof.}} Consider the quadratic storage function associated with the discrete-time bounded-real condition:
\begin{equation} 
V_q(x_{q,k}) = x_{q,k}^{\top}X_qx_{q,k} 
\label{eq:mimo_storage_function} 
\end{equation}
where $X_q=X_q^{\top}\succ0$. From the state equation in \eqref{eq:mimo_dm0_ss}, define the one-step variation of the storage function as:
\[ \Delta V_q(k) := V_q(x_{q,k+1}) - V_q(x_{q,k}) \]
Using the block definitions in \eqref{eq:mimo_brl_blocks},
\begin{equation} 
\small 
\Delta V_q(k) = 
\begin{bmatrix} 
x_{q,k}\\ w_{q,k} 
\end{bmatrix}^{\top} 
\begin{bmatrix} 
\Phi_{11,q} & \Phi_{12,q}\\ \Phi_{12,q}^{\top} & \Phi_{22,q} + (\gamma_q^{\star})^2I_{n_q} 
\end{bmatrix} 
\begin{bmatrix} 
x_{q,k}\\ w_{q,k} 
\end{bmatrix} 
\label{eq:mimo_storage_increment} 
\end{equation}
The channel output is
\begin{equation} 
v_{q,k} = C_qx_{q,k} + D_qw_{q,k} 
\label{eq:mimo_channel_output} 
\end{equation}
Using the Schur complement equivalence \cite{boyd-1994}, \eqref{eq:mimo_brl_lmi} is equivalent to \eqref{eq:mimo_brl_schur}. Since the matrix in \eqref{eq:mimo_brl_schur} is strictly negative definite, there exists a scalar $\varepsilon_q>0$, chosen such that $\varepsilon_q<(\gamma_q^{\star})^2$, for which premultiplication and postmultiplication by $[\,x_{q,k}^{\top}\;w_{q,k}^{\top}\,]$ and its transpose yield:
\begin{equation} 
\small 
\Delta V_q(k) + v_{q,k}^{\top}v_{q,k} - (\gamma_q^{\star})^2 w_{q,k}^{\top}w_{q,k} \leq -\varepsilon_q \left( \|x_{q,k}\|_2^2 + \|w_{q,k}\|_2^2 \right) 
\label{eq:mimo_strict_dissipation} 
\end{equation}
Thus, $V_q$ defines a strict quadratic dissipation inequality for the supply rate
\begin{equation} 
s_q(w_q,v_q) = (\gamma_q^{\star})^2 w_q^{\top}w_q - v_q^{\top}v_q 
\label{eq:mimo_supply_rate} 
\end{equation}
Summing \eqref{eq:mimo_strict_dissipation} from $k=0$ to $k=\tau$ gives
\begin{equation} 
\begin{aligned} 
V_q(x_{q,\tau+1}) - V_q(x_{q,0}) + \sum_{k=0}^{\tau} v_{q,k}^{\top}v_{q,k} + \varepsilon_q \sum_{k=0}^{\tau} \|x_{q,k}\|_2^2 \ \\ 
+ \varepsilon_q \sum_{k=0}^{\tau} \|w_{q,k}\|_2^2 \leq (\gamma_q^{\star})^2 \sum_{k=0}^{\tau} w_{q,k}^{\top}w_{q,k} \end{aligned} \label{eq:mimo_finite_horizon_dissipation} \end{equation}
Assumption \textup{(A5)} gives $x_{q,0}=0$ and therefore $V_q(x_{q,0})=0$. Since $X_q\succ0$, one also has $V_q(x_{q,\tau+1})\geq0$. Discarding the nonnegative state-storage and state-energy terms yields:
\begin{equation} 
\sum_{k=0}^{\tau} v_{q,k}^{\top}v_{q,k} \leq \left( (\gamma_q^{\star})^2 - \varepsilon_q \right) \sum_{k=0}^{\tau} w_{q,k}^{\top}w_{q,k} 
\label{eq:mimo_energy_bound} 
\end{equation}
Define
\begin{equation} 
\bar{\gamma}_q = \sqrt{ (\gamma_q^{\star})^2 - \varepsilon_q } 
\label{eq:mimo_strict_gain_bound} 
\end{equation}
Since $\varepsilon_q>0$, it follows that
$\bar{\gamma}_q<\gamma_q^{\star}$. Taking the limit $\tau\rightarrow\infty$ in \eqref{eq:mimo_energy_bound} for $w_q\in\ell_2$ yields:
\begin{equation}
\|v_q\|_2 \leq \bar{\gamma}_q\|w_q\|_2
\label{eq:mimo_l2_gain_bound}
\end{equation}
Hence, for every nonzero $w_q\in\ell_2$, the induced gain of the normalized robustness channel satisfies:
\begin{equation} 
\left\| G_{q,N}^{\mathrm{DM0}} \right\|_{\infty} \leq \bar{\gamma}_q < \gamma_q^{\star} = \frac{1}{\alpha_{q,N}^{\star}} 
\label{eq:mimo_strict_induced_gain} 
\end{equation}
which establishes \eqref{eq:theorem_induced_gain}. Now close the normalized feedback interconnection through:
\begin{equation} 
w_q = \Delta_q^{\mathrm{FB}}(v_q) 
\label{eq:mimo_full_block_feedback} 
\end{equation}
From assumption \textup{(A4)} and \eqref{eq:theorem_uncertainty_bound}:
\begin{equation} 
\left\| \Delta_q^{\mathrm{FB}} \right\|_{2\rightarrow2} \leq \alpha_{q,N}^{\star} 
\end{equation}
Combining this bound with \eqref{eq:theorem_induced_gain} gives:
\begin{equation} 
\left\| G_{q,N}^{\mathrm{DM0}} \right\|_{\infty} \left\| \Delta_q^{\mathrm{FB}} \right\|_{2\rightarrow2} < \frac{1}{\alpha_{q,N}^{\star}} \alpha_{q,N}^{\star} = 1 
\label{eq:mimo_small_gain_condition} 
\end{equation}
The small-gain theorem therefore guarantees finite-gain $\ell_2$ stability of the normalized feedback interconnection for every admissible $\Delta_q^{\mathrm{FB}}$. Consider now any diagonal balanced-disk perturbation:
\begin{equation} 
\Delta_q^{\mathrm{D}} \in \mathbb{D}_q(\alpha_{q,N}^{\star}) 
\label{eq:mimo_diagonal_subset} 
\end{equation}
By definition of $\mathbb{D}_q(\alpha_{q,N}^{\star})$:
\begin{equation} 
\left\| \Delta_q^{\mathrm{D}} \right\|_2 = \max_i |\delta_{q,i}| < \alpha_{q,N}^{\star} 
\label{eq:mimo_diagonal_norm} 
\end{equation}
Hence, every admissible diagonal perturbation belongs to the certified full-block uncertainty class. For such perturbations, the factorization in \eqref{eq:disk_return_difference_factorization} gives:
\begin{equation} 
\left( I_{n_q} - \Delta_q^{\mathrm{D}} G_{q,N}^{\mathrm{DM0}} \right) \left( I_{n_q} + L_{q,N} \right) 
\label{eq:mimo_disk_factor_final} 
\end{equation}
as the uncertainty-dependent representation of the balanced-disk perturbed return difference. Since the nominal interconnection is internally stable by \textup{(A1)} and the normalized feedback factor is robustly stable by the preceding small-gain argument, the original balanced-disk perturbed interconnection is internally stable for every $\Delta_q^{\mathrm{D}}\in\mathbb{D}_q(\alpha_{q,N}^{\star})$. Finally $\alpha_{q,N}^{\star} \leq \alpha_{q,T}^{\mathrm{DM}}$, by construction, so the certified radius is explicitly bounded by the corresponding teacher reference margin. The argument applies identically to $q=I$ and $q=O$, with only the dimensions and ordering of the associated return-ratio and robustness-channel matrices changing between the two perturbation locations.
\hfill$\square$

\medskip
\noindent
\textit{\textbf{Remark 1 (Direct and certified uncertainty descriptions).}} The direct multiloop margin $\alpha_{q,N}^{\mathrm{DM}}$ retains the diagonal perturbation structure $\Delta_q^{\mathrm{D}}$, whereas Theorem~1 certifies robustness against the broader full-block norm-bounded class $\Delta_q^{\mathrm{FB}}$. Since every admissible diagonal disk perturbation is contained in the full-block uncertainty class, the certified margin satisfies:
\begin{equation} 
\alpha_{q,N}^{\mathrm{LMI}} \leq \min \left\{ \alpha_{q,N}^{\mathrm{DM}}, \alpha_{q,T}^{\mathrm{DM}} \right\} 
\label{eq:direct_certified_ordering} 
\end{equation}
Small discrepancies from this ordering in numerical computations may arise from the tolerances used in the direct disk-margin calculation, LMI feasibility test, and bisection procedure.

\subsection{Certified Inherited Margin and Algorithm}
\label{subsec:certified_margin_algorithm}

Theorem~1 provides a feasibility test for a fixed candidate radius $\alpha_{q,N}^{\star}$. The largest teacher-bounded radius certified by this condition is defined as:
\begin{equation} 
\mathcal{A}_{q,N} = \{0\} \cup \left\{ \alpha \in \left( 0, \alpha_{q,T}^{\mathrm{DM}} \right]: \eqref{eq:mimo_brl_lmi} \text{ is feasible} \right\} 
\label{eq:feasible_certified_set} 
\end{equation}
Then
\begin{equation} 
\alpha_{q,N}^{\mathrm{LMI}} = \sup \mathcal{A}_{q,N} 
\label{eq:certified_lmi_radius} 
\end{equation}
The explicit inclusion of $\{0\}$ ensures that $\alpha_{q,N}^{\mathrm{LMI}}=0$ when no positive candidate radius is feasible, while avoiding evaluation of $\gamma_q^{\star}=1/\alpha_{q,N}^{\star}$ at $\alpha_{q,N}^{\star}=0$. The associated teacher-referenced inherited robustness fraction is:
\begin{equation} 
\boxed{ \rho_{q,N}^{\mathrm{LMI}} = \frac{ \alpha_{q,N}^{\mathrm{LMI}} }{ \alpha_{q,T}^{\mathrm{DM}} } \qquad q\in\{I,O\} } 
\label{eq:certified_lmi_fraction} 
\end{equation}
and therefore satisfies $0\leq\rho_{q,N}^{\mathrm{LMI}}\leq1$. For fixed $q$, feasibility of \eqref{eq:mimo_brl_lmi} is monotone with respect to the candidate radius. Indeed, decreasing $\alpha_{q,N}^{\star}$ increases $\gamma_q^{\star}=1/\alpha_{q,N}^{\star}$ and therefore relaxes the bounded-real condition. Consequently, the supremum in \eqref{eq:certified_lmi_radius} can be computed efficiently by bisection over the teacher-bounded interval. The complete post-training certification procedure is summarized in Algorithm~\ref{alg:mimo_certification}.

\begin{algorithm}[!t]
\caption{Post-training multivariable robustness inheritance certification.}
\label{alg:mimo_certification}
\scriptsize
\begin{algorithmic}[1]
\Require $G(z)$, trained $K_N$, operating regressor $\xi_N^\star$, teacher margins $\alpha_{q,T}^{\mathrm{DM}}$, and tolerance $\varepsilon_\alpha$
\Ensure $\alpha_{q,N}^{\mathrm{DM}}$, $\rho_{q,N}^{\mathrm{DM}}$, $\alpha_{q,N}^{\mathrm{LMI}}$, and $\rho_{q,N}^{\mathrm{LMI}}$, $q\in\{I,O\}$
\State Construct the complete frozen local-affine controller $K_{N,0}(z)$ at $\xi_N^\star$
\If{$(G,K_{N,0})$ is not internally stable}
\State Set all reported robustness quantities to zero and terminate
\EndIf
\For{$q\in\{I,O\}$}
\State Compute $\alpha_{q,N}^{\mathrm{DM}}$ and $\rho_{q,N}^{\mathrm{DM}} = \alpha_{q,N}^{\mathrm{DM}}/ \alpha_{q,T}^{\mathrm{DM}}$
\State Set $L_{q,N}=K_{N,0}G$ if $q=I$, and $L_{q,N}=GK_{N,0}$ if $q=O$
\State Form $G_{q,N}^{\mathrm{DM0}} = (S_{q,N}-T_{q,N})/2$ and obtain $(A_q,B_q,C_q,D_q)$
\State Set $\alpha_{\mathrm{low}}=0$ and $\alpha_{\mathrm{high}} = \alpha_{q,T}^{\mathrm{DM}}$
\While{$\alpha_{\mathrm{high}}-\alpha_{\mathrm{low}}>\varepsilon_\alpha$}
\State $\alpha^\star \gets (\alpha_{\mathrm{low}} + \alpha_{\mathrm{high}})/2$, $\gamma^\star\gets1/\alpha^\star$
\If{\eqref{eq:mimo_brl_lmi} is feasible for some $X_q\succ0$}
\State $\alpha_{\mathrm{low}}\gets\alpha^\star$
\Else
\State $\alpha_{\mathrm{high}}\gets\alpha^\star$
\EndIf
\EndWhile
\State $\alpha_{q,N}^{\mathrm{LMI}} \gets \alpha_{\mathrm{low}}$
\State $\rho_{q,N}^{\mathrm{LMI}} \gets \alpha_{q,N}^{\mathrm{LMI}}/ \alpha_{q,T}^{\mathrm{DM}}$
\EndFor
\State
\Return
$\{ \alpha_{q,N}^{\mathrm{DM}}, \rho_{q,N}^{\mathrm{DM}}, \alpha_{q,N}^{\mathrm{LMI}}, \rho_{q,N}^{\mathrm{LMI}} \}_{q\in\{I,O\}}$
\end{algorithmic}
\end{algorithm}

\medskip
\noindent
\textit{\textbf{Remark 2 (Post-training implementation and numerical verification).}} The proposed certification procedure is entirely post-training. Neither the bounded-real condition nor the IQC multiplier is imposed during neural controller learning, and the trained network parameters remain unchanged throughout the analysis. The numerical implementation therefore requires only the frozen local-affine controller, the nominal plant model, and the teacher input and output side reference margins. To guard against numerical false positives, feasibility should be verified a posteriori by confirming positive definiteness of the recovered storage matrix and strict negativity of the evaluated bounded-real matrix within the numerical tolerances adopted by the solver.
\section{Nonlinear Three-Tank Case Study}
\label{sec:Implementation}

The proposed post-training robustness-inheritance framework is evaluated on the nonlinear Sim3Tanks benchmark \cite{farias-2018}. The nonlinear process model is retained for closed-loop training and autonomous validation, whereas a nominal discrete-time MIMO model around the selected operating point is used for teacher-controller design and local-affine robustness certification. The purpose of the case study is twofold: first, to instantiate the general framework developed in Sections~\ref{sec:problem} and~\ref{sec:certification}; and second, to examine how different neural replacement scopes and training strategies affect the robustness inherited from the same teacher.

\subsection{Three-Tank Process}
\label{subsec:three_tank_process}

\begin{figure}
    \centering
    \includegraphics[width=0.95\columnwidth]{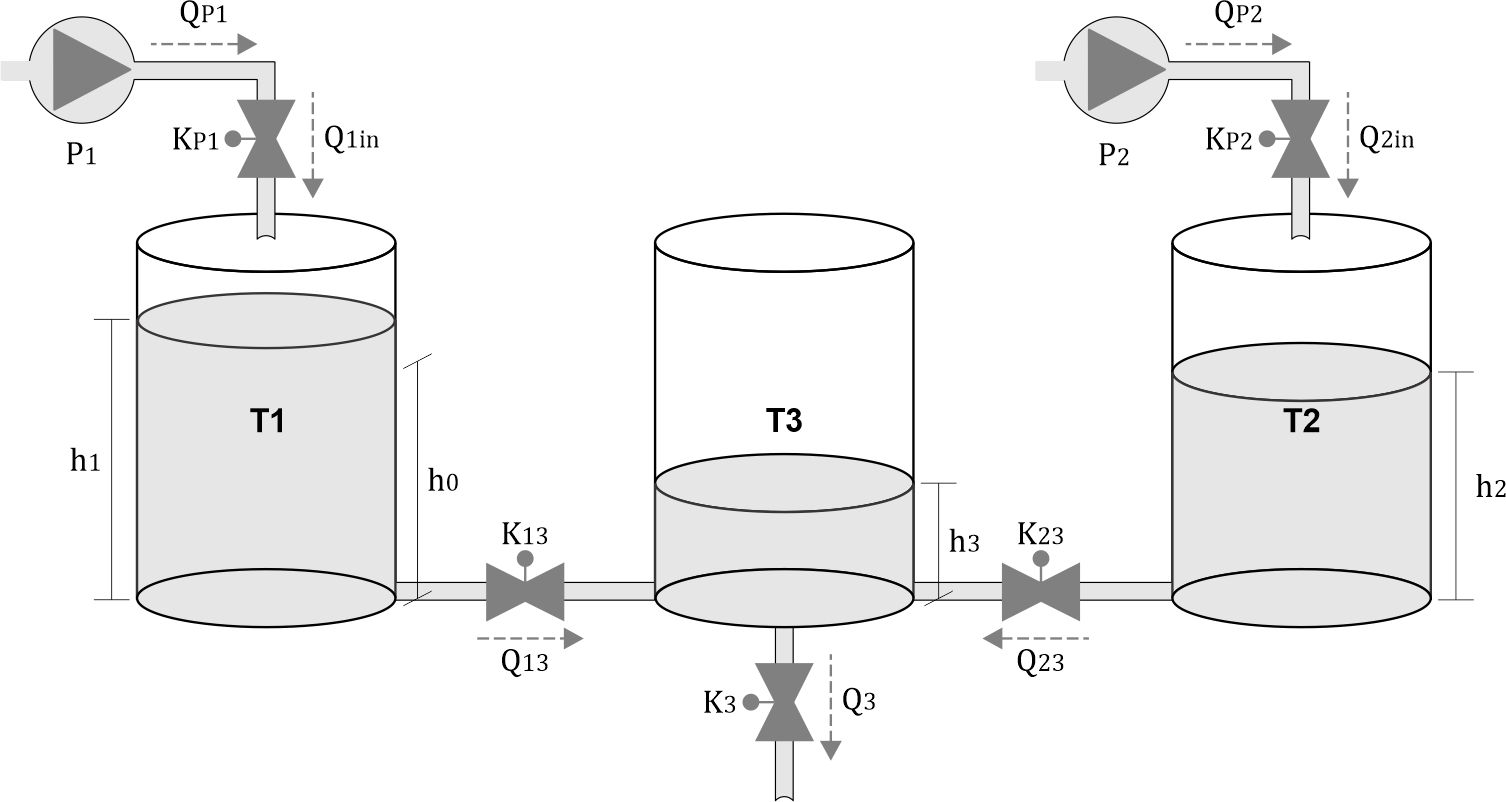}
    \caption{Nonlinear three-tank process diagram \cite{farias-2018}.}
    \label{fig:sim3tanks_process}
\end{figure}

The Sim3Tanks benchmark consists of three hydraulically interconnected cylindrical tanks, denoted by T1, T2, and T3, with liquid levels $h_1$, $h_2$, and $h_3$, respectively. Two independently actuated pumps supply the outer tanks, while the intertank flows $Q_{13}$ and $Q_{23}$ couple T1 and T2 to the central tank T3, which discharges through the outlet flow $Q_3$. The process configuration is shown in Fig.~\ref{fig:sim3tanks_process}.
The hydraulic dynamics satisfy the mass-balance equations:
\begin{equation}
\begin{aligned}
A_T\dot h_1 &= Q_{1\mathrm{in}}-Q_{13}\\
A_T\dot h_2 &= Q_{2\mathrm{in}}-Q_{23}\\
A_T\dot h_3 &= Q_{13}+Q_{23}-Q_3
\end{aligned}
\label{eq:sim3tanks_balance}
\end{equation}
where $A_T$ denotes the tank cross-sectional area. The intertank and outlet flows are nonlinear functions of the corresponding hydraulic-head differences, while the complete pump, valve, and flow relations follow the original Sim3Tanks implementation \cite{farias-2018}. The benchmark parameters used in this study correspond to cylindrical tanks of radius $5$ cm and height $50$ cm, connecting pipes of radius $0.6$ cm, gravitational acceleration $981$ cm/s$^2$, and pump-flow limits of $0$--$120$ cm$^3$/s. Process faults and measurement noise are disabled to isolate the effects associated with neural-controller replacement. The process state, manipulated input, and controlled output vectors are defined as:
\begin{equation}
\small
x= \begin{bmatrix} h_1 & h_2 & h_3 \end{bmatrix}^{\top}, \ u= \begin{bmatrix} Q_{P1} & Q_{P2} \end{bmatrix}^{\top}, \ y= \begin{bmatrix} h_1 & h_2 \end{bmatrix}^{\top}
\label{eq:three_tank_variables}
\end{equation}
such that the third tank acts as an internal coupled process state. The selected operating point and sampling period are:
\begin{equation}
\begin{aligned}
x^\star &= \begin{bmatrix} 13.7970 & 11.8844 & 10.2008 \end{bmatrix}^{\top}\mathrm{cm}\\
y^\star &= \begin{bmatrix} 13.7970 & 11.8844 \end{bmatrix}^{\top}\mathrm{cm}\\
u^\star &= \begin{bmatrix} 95 & 65 \end{bmatrix}^{\top}\mathrm{cm^3/s}, \qquad T_s=0.1\ \mathrm{s}
\end{aligned}
\label{eq:three_tank_operating_point}
\end{equation}
For controller design and robustness analysis, the nonlinear simulator is numerically linearized around $(x^\star,u^\star)$. The resulting discrete-time model is expressed in deviation coordinates as:
\begin{equation}
\begin{aligned}
\widetilde{x}_{k+1} &= A_p\widetilde{x}_k+B_p\widetilde{u}_k\\
\widetilde{y}_k &= C_p\widetilde{x}_k+D_p\widetilde{u}_k
\end{aligned}
\label{eq:three_tank_nominal_model}
\end{equation}
with corresponding $2\times2$ transfer matrix
\begin{equation}
G(z) = C_p(zI-A_p)^{-1}B_p+D_p
\label{eq:three_tank_G}
\end{equation}
This nominal realization is used consistently for teacher-controller design, direct multiloop disk-margin computation, and the local-affine certification procedure developed in Section~\ref{sec:certification}. The nonlinear simulator, rather than this local model, is retained for training-data generation and autonomous closed-loop evaluation.

The original Sim3Tanks implementation also includes decentralized PID controllers for baseline closed-loop operation. These controllers were used only to verify the correct operation of the benchmark and are not employed as either the teacher or the robustness reference in the present study. Their particular tuning and closed-loop performance are therefore not part of the subsequent neural-controller and robustness analyses. Instead, the nominal MIMO model obtained around \eqref{eq:three_tank_operating_point} is used to design the structured teacher controller introduced next.
\subsection{Structured MIMO Teacher Controller}
\label{subsec:teacher_case_study}

To instantiate the general teacher controller $K_T$ introduced in Section~\ref{subsec:mimo_configuration}, the case study employs a structured MIMO controller. It is composed of a decentralized PI controller layer and a dynamic decoupling layer according to:
\begin{equation}
K_T(z)\equiv K_{\mathrm{TT}}(z)=D_T(z)C_T(z)
\label{eq:teacher_case_decomposition}
\end{equation}
where $C_T(z)$ contains the two regulating loops and $D_T(z)$ provides dynamic interaction compensation. The PI controllers are designed around the nominal operating point and discretized using the Tustin transformation, yielding
\begin{equation}
\small
C_T(z)=
\begin{bmatrix}
\dfrac{17.89z-17.71}{z-1} & 0 \\[6pt]
0 & \dfrac{20.27z-20.07}{z-1}
\end{bmatrix}
\label{eq:teacher_PI_bank}
\end{equation}
with continuous-time SIMC tuning parameters \cite{skogestad-2002}:
\begin{equation}
\small
K_{p,1}=17.80 \quad K_{i,1}=1.78 \quad K_{p,2}=20.17 \quad K_{i,2}=2.01
\label{eq:teacher_PI_parameters}
\end{equation}
The dynamic decoupling layer is:
\begin{equation}
D_T(z) = \begin{bmatrix}
1 & d_{12}(z)\\
d_{21}(z) & 1
\end{bmatrix}
\label{eq:teacher_decoupler_case}
\end{equation}
The cross-decoupling elements are obtained from the nominal continuous-time MIMO model as $d_{12}(s)=-g_{12}(s)/g_{11}(s)$ and $d_{21}(s)=-g_{21}(s)/g_{22}(s)$, thereby compensating the nominal cross-channel dynamics, and are subsequently discretized using the Tustin transformation with $T_s=0.1$~s. The resulting discrete-time elements are:
\begin{equation}
\small
\begin{aligned}
d_{12}(z) &= \frac{ -9.95{\times}10^{-5} -2{\times}10^{-4}z^{-1} -9.95{\times}10^{-5}z^{-2} }{ 1-1.93z^{-1}+0.93z^{-2} }\\
d_{21}(z) &= \frac{ -10{\times}10^{-5} -2{\times}10^{-4}z^{-1} -10{\times}10^{-5}z^{-2} }{ 1-1.93z^{-1}+0.93z^{-2} }
\end{aligned}
\label{eq:teacher_dynamic_decoupler}
\end{equation}
The teacher is implemented in deviation coordinates. The virtual regulating action:
\begin{equation}
v_k=C_T(z)e_k
\label{eq:teacher_virtual_action}
\end{equation}
is processed by $D_T(z)$ to generate the incremental pump command
\begin{equation}
\Delta u_k=D_T(z)v_k
\label{eq:teacher_incremental_action}
\end{equation}
while the physical actuator input is:
\begin{equation}
u_k = \operatorname{sat}_{[0,120]} \left( u^\star+\Delta u_k \right)
\label{eq:teacher_physical_input}
\end{equation}
The internal recursive states of both $C_T(z)$ and $D_T(z)$ are retained during nonlinear simulation. This controller therefore provides both the supervisory trajectories used for imitation learning and the reference multivariable robustness margins required by the inheritance framework.

\subsection{Neural Replacement Configurations}
\label{subsec:mimo_replacement}

\begin{figure*}[!t]
    \centering
    \includegraphics[width=0.80\textwidth]{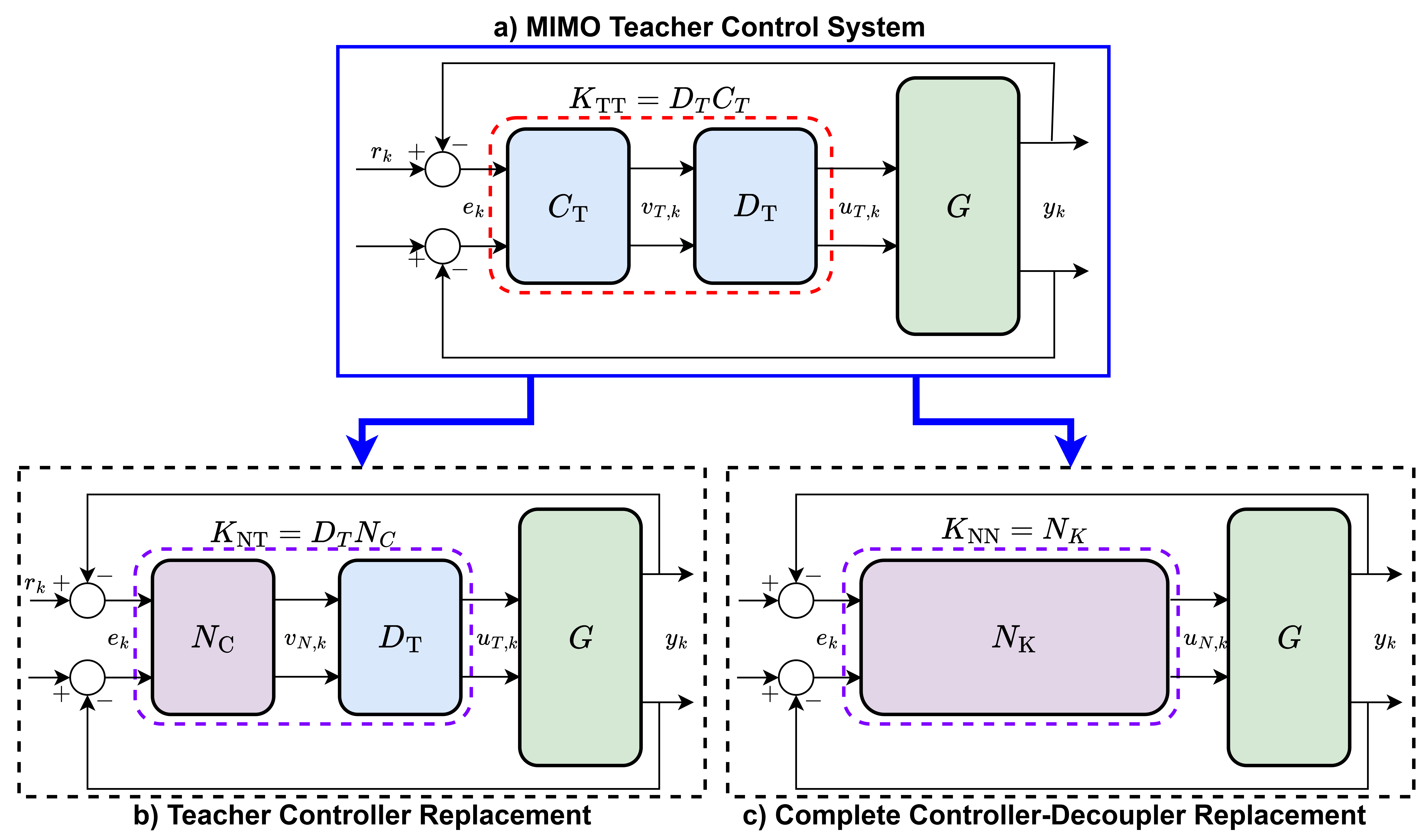}
    \caption{Neural-controller replacement configurations considered in the numerical study: (a) structured MIMO teacher $K_{\mathrm{TT}}=D_TC_T$; (b) component-level replacement $K_{\mathrm{NT}}=D_TN_C$; and (c) complete replacement $K_{\mathrm{NN}}=N_K$.}
    \label{fig:mimo_controller_replacement}
\end{figure*}

The general formulation of Sections~\ref{sec:problem} and~\ref{sec:certification} does not require a particular internal architecture for the deployed neural controller. To evaluate the framework under different replacement scopes, two case-study realizations of $K_N$ are considered, as illustrated in Fig.~\ref{fig:mimo_controller_replacement}. Both use the same plant, operating point, teacher, actuator constraints, and feedback objective; they differ only in the portion of the teacher control law represented by the neural mapping.
For component-level replacement, the regulating layer $C_T$ is approximated by the trained neural mapping $N_C$, while the exact decoupling dynamics remain explicitly implemented. Let
\begin{equation}
v_{N,k} = N_C(\xi_{C,k};\theta_C)
\label{eq:NC_mapping_case}
\end{equation}
where $\xi_{C,k}$ denotes the associated causal regressor. The incremental manipulated action is then generated according to:
\begin{equation}
\Delta u_{N,k} = D_T(z)v_{N,k}
\label{eq:KNT_output_case}
\end{equation}
which defines the deployed component-level neural controller
\begin{equation}
K_{\mathrm{NT}}(z) = D_T(z)N_C
\label{eq:KNT_definition_case}
\end{equation}
For complete replacement, the neural controller approximates the composite mapping from the tracking information to the incremental manipulated variables. In this case:
\begin{equation}
\Delta u_{N,k} = N_K(\xi_{K,k};\theta_K)
\label{eq:NK_mapping_case}
\end{equation}
and the deployed controller is denoted by:
\begin{equation}
K_{\mathrm{NN}} = N_K
\label{eq:KNN_definition_case}
\end{equation}
In both configurations, the physical pump commands are obtained by adding the nominal input $u^\star$ and applying the same actuator saturation limits as for the teacher. The distinction between the two configurations is therefore the replacement scope: $K_{\mathrm{NT}}$ learns the regulating component while retaining $D_T(z)$ explicitly, whereas $K_{\mathrm{NN}}$ learns the complete composite control mapping. The relation with the general local-affine formulation of Section~\ref{subsec:local_affine_replacement} is obtained after freezing the corresponding neural mapping at the nominal operating regressor. For component-level replacement:
\begin{equation}
K_{\mathrm{NT},0}(z) = D_T(z)N_{C,0}(z)
\label{eq:KNT_local_case}
\end{equation}
whereas for complete replacement
\begin{equation}
K_{\mathrm{NN},0}(z) = N_{K,0}(z)
\label{eq:KNN_local_case}
\end{equation}
Thus, $K_{\mathrm{NT},0}$ and $K_{\mathrm{NN},0}$ are two case-study instances of the generic frozen controller $K_{N,0}$ used in the certification framework. The theoretical development therefore applies to both configurations without modification.

\subsection{Neural Architectures and Training}
\label{subsec:nn_training_case_study}

The comparative study combines the two replacement scopes in Fig.~\ref{fig:mimo_controller_replacement} with BL and ESS \cite{Pau2,Pau1}, resulting in the four trained controllers summarized in Table~\ref{tab:neural_replacement_configurations}.
\begin{table}[!t]
\centering
\caption{Neural-controller configurations used in the comparative study.}
\label{tab:neural_replacement_configurations}
\footnotesize
\setlength{\tabcolsep}{2.8pt}
\renewcommand{\arraystretch}{1.08}
\resizebox{\columnwidth}{!}{%
\begin{tabular}{lccccc}
\hline
Controller & Scope & Target mapping & Explicit dynamics & Training & Architecture \\
\hline
$K_{\mathrm{NT}}^{\mathrm{BL}}$ & Component & $C_T$ & $D_T(z)$ & BL & $(12\!-\!32\!-\!32\!-\!1)\times2$ \\
$K_{\mathrm{NT}}^{\mathrm{ESS}}$ & Component & $C_T$ & $D_T(z)$ & ESS & $(12\!-\!32\!-\!32\!-\!1)\times2$ \\
$K_{\mathrm{NN}}^{\mathrm{BL}}$ & Complete & $D_T(z)C_T(z)$ & -- & BL & $(10\!-\!32\!-\!32\!-\!1)\times2$ \\
$K_{\mathrm{NN}}^{\mathrm{ESS}}$ & Complete & $D_T(z)C_T(z)$ & -- & ESS & $(10\!-\!32\!-\!32\!-\!1)\times2$ \\
\hline
\end{tabular}%
}
\end{table}
For component-level replacement, one scalar neural network is assigned to each regulating loop. The regressor of network $i\in\{1,2\}$ is:
\begin{equation}
\small
\xi_{C,i,k} = \begin{bmatrix} e_i(k) & \cdots & e_i(k-9) & I_i(k) & v_{i,\mathrm{app}}(k-1) \end{bmatrix}^{\top}
\label{eq:NT_case_regressor}
\end{equation}
where
\begin{equation}
I_i(k) = I_i(k-1)+T_se_i(k)
\label{eq:NT_integral_update}
\end{equation}
is updated before network evaluation and $v_{i,\mathrm{app}}(k-1)$ denotes the previously applied virtual regulating action. Each regressor therefore contains ten error samples, one accumulated-error state, and one previous-action sample, resulting in a $12$-dimensional input. The two network outputs form $v_{N,k}$ and are subsequently processed by the exact teacher decoupler $D_T(z)$. For complete replacement, each network represents one row of the composite multivariable control mapping and receives information from both tracking-error channels. Defining
\begin{equation}
\small
e_{12,k} = [e_1(k) \ \ e_1(k-1) \ \ e_1(k-2) \ \ e_2(k) \ \ e_2(k-1) \ \ e_2(k-2) ]^{\top}
\label{eq:complete_error_history}
\end{equation}
the corresponding regressor is:
\begin{equation}
\small
\xi_{K,i,k} = [e_{12,k}^{\top} \ \ I_1(k) \ \ I_2(k) \ \ \Delta u_{i,\mathrm{app}}(k-1) \ \ \Delta u_{i,\mathrm{app}}(k-2)]^{\top}
\label{eq:NN_case_regressor}
\end{equation}
where
\begin{equation}
\Delta u_{i,\mathrm{app}}(k) = u_i(k)-u_i^\star
\label{eq:complete_applied_increment}
\end{equation}
denotes the physically applied incremental pump action. The resulting input dimension is $10$ for each complete-replacement network. In this configuration, cross-channel coordination is represented implicitly by the learned composite mapping rather than by an explicitly implemented $D_T(z)$ block. All networks are feedforward multilayer perceptrons with two hidden layers of $32$ neurons, LeakyReLU activation functions with negative slope $0.01$, and a scalar linear output. Inputs and targets are standardized using statistics computed from the training data. The complete-replacement networks additionally employ equilibrium preserving output centering such that the incremental neural control action vanishes at the nominal regressor. This choice is specific to the present implementation and is not required by the general local-affine formulation developed in Section~\ref{subsec:local_affine_replacement}. 
\noindent The BL controllers are obtained through offline supervised imitation of teacher-generated closed-loop trajectories. Training data combine a broad $\pm30\%$ operating envelope with a dedicated $\pm5\%$ local dataset. ESS additionally exposes the neural controllers to states generated by their own recursively applied actions while retaining access to the exact teacher. At each training step, the propagated action is constructed as:
\begin{equation}
\zeta_k^{\mathrm{mix}} = (1-p_N)\zeta_{T,k} + p_N\zeta_{N,k}
\label{eq:ESS_mixed_action}
\end{equation}
where $\zeta=v$ for component-level replacement and $\zeta=\Delta u$ for complete replacement, while $p_N$ increases according to the scheduled-sampling policy. BL therefore emphasizes teacher imitation under teacher-generated state distributions, whereas ESS progressively exposes the networks to the distribution shift induced by autonomous neural-controller deployment \cite{comas-2026}. Model selection is based on validation performance subject to a Schur-stability admissibility test of the corresponding nominal local-affine closed-loop. Neither the direct multiloop disk margins nor the robustness quantities developed in Section~\ref{sec:certification} are included in the training objective or used for parameter selection. The robustness assessment reported below is therefore strictly post-training.

\subsection{Validation and Certification Protocol}
\label{subsec:validation_certification_protocol}

The deployed nonlinear controllers are evaluated autonomously on the complete Sim3Tanks model using deterministic reference trajectories centered at the nominal operating point. Two validation envelopes are considered
\begin{equation}
\mathcal{L}_{4}: \left| \widetilde r_i \right| \leq 0.04y_i^\star, \qquad \mathcal{G}_{15}: \left| \widetilde r_i \right| \leq 0.15y_i^\star
\label{eq:validation_envelopes}
\end{equation}
The local trajectory $\mathcal{L}_4$ remains within the dedicated $\pm5\%$ development region, whereas $\mathcal{G}_{15}$ provides a broader nonlinear test while remaining within the $\pm30\%$ training envelope. Both tests begin with a $60$ s equilibrium warm-up and subsequently use $80$ s reference segments connected by $8$ s ramps. The trajectories excite independent, common-mode, differential-mode, and mixed-sign variations of the two controlled levels, together with repeated returns to the nominal operating point. The closed-loop behavior is quantified by:
\begin{align}
\mathrm{IAE} &= T_s\sum_k \|e_k\| \\
\mathrm{ISE} &= T_s\sum_k e_k^{\top}e_k \\
\mathrm{TV}_u &= \sum_{k=1}^{N-1}\|u_k-u_{k-1}\|
\label{eq:nonlinear_validation_metrics}
\end{align}
together with the peak tracking error $\|e\|_{\infty}$ and the percentage of actuator samples reaching the physical saturation limits. These quantities characterize autonomous nonlinear closed-loop behavior independently of the subsequent robustness analysis. The representativeness of the frozen local-affine realization along each nonlinear trajectory is further assessed using four complementary diagnostics. Mean neuron agreement (MNA) measures the proportion of hidden-neuron activation states that coincide with the nominal frozen pattern. The standardized regressor distance $d_{\xi,95}^{\mathrm{std}}$ denotes the $95$th percentile of the normalized Euclidean displacement from the operating regressor. The local-affine discrepancy $\varepsilon_{\mathrm{LA},95}$ quantifies the $95$th-percentile difference between the nonlinear network output and its frozen local-affine prediction, normalized by the corresponding target scale. Finally, the near-kink neuron statistic (NKNS) measures the fraction of hidden-neuron samples with pre-activations lying within $10^{-6}$ of an activation boundary. Equilibrium warm-up samples are excluded from these consistency diagnostics. These quantities are used as empirical indicators of local-affine representativeness along the tested trajectories and do not constitute a certificate of activation-cell containment.

\noindent Robustness analysis is performed only after training and model selection. For each $K_N \in \left\{ K_{\mathrm{NT}}^{\mathrm{BL}}, K_{\mathrm{NT}}^{\mathrm{ESS}}, K_{\mathrm{NN}}^{\mathrm{BL}}, K_{\mathrm{NN}}^{\mathrm{ESS}} \right\}$, the nominal activation pattern is frozen and the corresponding complete local-affine controller $K_{N,0}$ is constructed according to Section~\ref{subsec:local_affine_replacement}. For the two replacement scopes, these realizations correspond to \eqref{eq:KNT_local_case} and \eqref{eq:KNN_local_case}, respectively. Nominal internal stability is verified first, after which the direct balanced input and output side multiloop margins $\alpha_{I,N}^{\mathrm{DM}}$ and $\alpha_{O,N}^{\mathrm{DM}}$ are evaluated using the perturbation configurations introduced in Fig.~\ref{fig:mimo_disk_channels}. The teacher reference margins are computed from $K_T\equiv K_{\mathrm{TT}}$ using the same nominal plant-controller partition and are denoted by
\begin{equation}
\alpha_{I,T}^{\mathrm{DM}}, \qquad \alpha_{O,T}^{\mathrm{DM}}
\label{eq:teacher_case_reference_margins}
\end{equation}
Algorithm~\ref{alg:mimo_certification} is then applied independently to the input and output side robustness channels. The bounded-real feasibility problems are solved through YALMIP using MATLAB LMI Lab, with bisection tolerance $\varepsilon_\alpha=10^{-6}$. Each feasible solution is verified a posteriori by checking positive definiteness of the recovered storage matrix and strict negativity of the evaluated bounded-real matrix within a numerical tolerance of $10^{-6}$. The resulting $\alpha_{q,N}^{\mathrm{LMI}}$ and $\rho_{q,N}^{\mathrm{LMI}}$ therefore constitute post-training local-affine robustness certificates and are subsequently compared with the corresponding direct multiloop robustness quantities.

\section{Results and Discussion}
\label{sec:Results}

The results are discussed from a framework-first perspective. The post-training multivariable robustness quantities are examined first to evaluate the operation of the proposed certification procedure and the relation between the direct and certified uncertainty descriptions. The autonomous nonlinear responses are then used to contextualize these robustness results at the trajectory level, while the local-affine diagnostics quantify how representative the frozen realizations remain as the operating excursion increases.

\subsection{Multivariable Robustness Inheritance}
\label{subsec:robustness_results}

The direct and certified robustness results are reported in Table~\ref{tab:mimo_robustness_inheritance}. For the structured teacher used in this case study, the input and output side reference margins coincide $\alpha_{I,T}^{\mathrm{DM}} = \alpha_{O,T}^{\mathrm{DM}} = 1.9454$, although equality between both perturbation sides is not required by the general formulation. The remaining entries correspond to the frozen local-affine realizations of the four trained neural controllers.
\begin{table*}[!t]
\centering
\caption{Direct and certified input and output side multiloop robustness results for the frozen local-affine neural controllers.}
\label{tab:mimo_robustness_inheritance}
\small
\begin{tabular}{lllcccccccc}
\hline
& & & \multicolumn{4}{c}{inputSide Margins} & \multicolumn{4}{c}{output side Margins} \\
\cline{4-7}\cline{8-11}
Controller & Scope & Training & \(\alpha_I^{\mathrm{DM}}\) & \(\rho_I^{\mathrm{DM}}[\%]\) & \(\alpha_I^{\mathrm{LMI}}\) & \(\rho_I^{\mathrm{LMI}}[\%]\) & \(\alpha_O^{\mathrm{DM}}\) & \(\rho_O^{\mathrm{DM}}[\%]\) & \(\alpha_O^{\mathrm{LMI}}\) & \(\rho_O^{\mathrm{LMI}}[\%]\) \\
\hline
$K_{\mathrm{NT}}^{\mathrm{BL}}$ & Component & BL & 1.8313 & 94.14 & 1.8312 & 94.13 & 1.8313 & 94.14 & 1.8312 & 94.13 \\
$K_{\mathrm{NN}}^{\mathrm{BL}}$ & Complete & BL & 1.6988 & 87.32 & 1.5875 & 81.61 & 1.6018 & 82.34 & 1.5827 & 81.36 \\
$K_{\mathrm{NT}}^{\mathrm{ESS}}$ & Component & ESS & 1.1828 & 60.80 & 1.1836 & 60.84 & 1.2094 & 62.17 & 1.2104 & 62.22 \\
$K_{\mathrm{NN}}^{\mathrm{ESS}}$ & Complete & ESS & 1.1130 & 57.21 & 1.0818 & 55.61 & 1.1510 & 59.16 & 1.1043 & 56.76 \\
\hline
\multicolumn{11}{c}{ \footnotesize Teacher reference margins: \(\alpha_{I,T}^{\mathrm{DM}}=1.9454\) and \(\alpha_{O,T}^{\mathrm{DM}}=1.9454\) } \\
\hline
\end{tabular}
\end{table*}
\begin{figure}
\centering
\includegraphics[width=0.90\columnwidth]{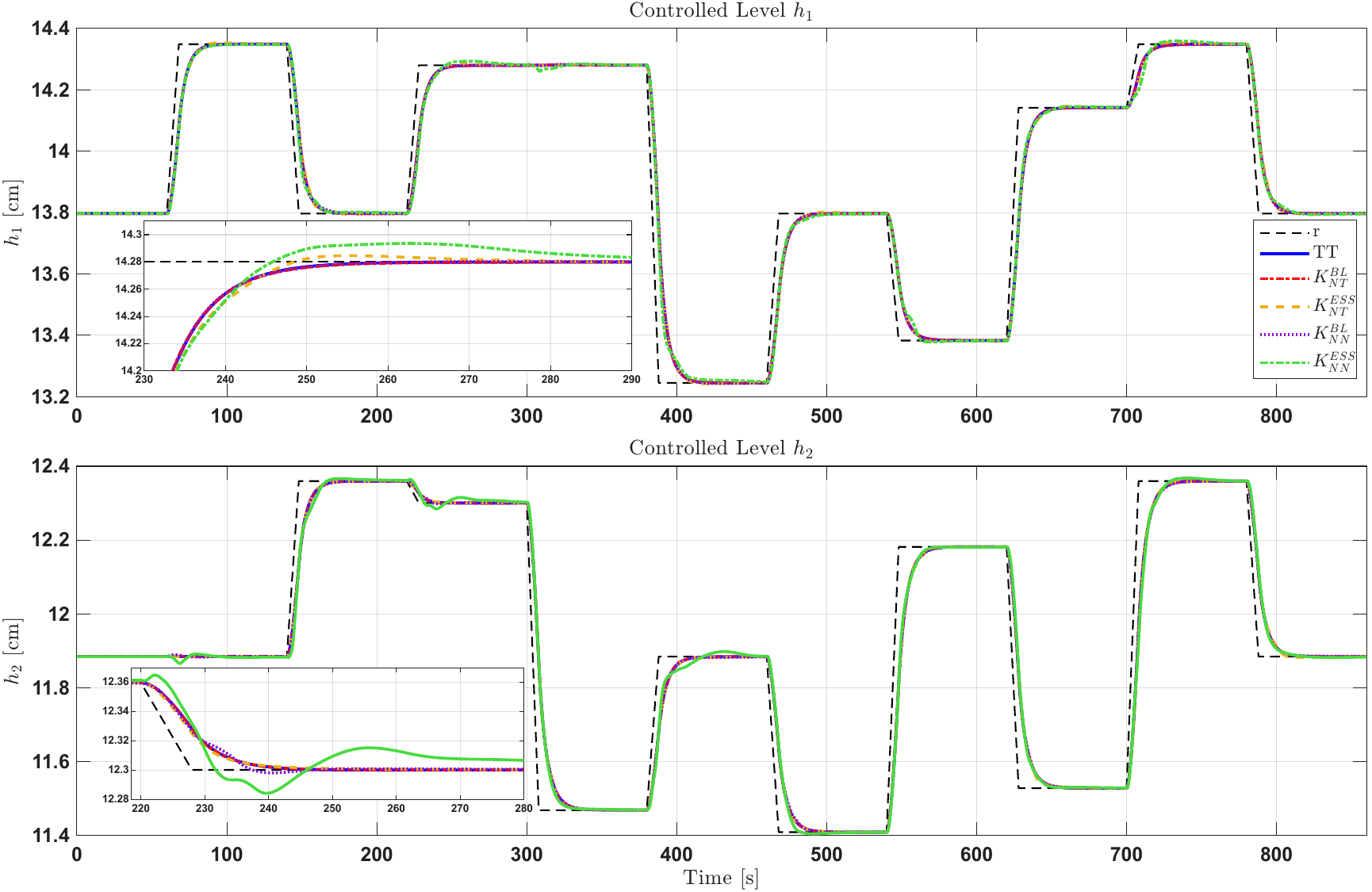}
\caption{Autonomous nonlinear level responses within the $\mathcal{L}_4$ validation envelope. Insets highlight representative transient differences between the teacher and neural controllers.}
\label{fig:levels_L4}
\end{figure}
The first relevant observation concerns the relation between the direct multiloop disk margins and the certified margins produced by Theorem~1. For $K_{\mathrm{NT}}^{\mathrm{BL}}$, the direct and certified values are nearly coincident on both perturbation sides, indicating that the full-block relaxation introduces very little additional conservatism for this frozen realization. A more visible separation appears for $K_{\mathrm{NN}}^{\mathrm{BL}}$, especially on the input side, where the direct margin decreases from $1.6988$ to a certified value of $1.5875$. The same distinction is present, although less pronounced, for $K_{\mathrm{NN}}^{\mathrm{ESS}}$. These differences are consistent with the uncertainty descriptions established in Section~\ref{sec:certification}: the direct margin preserves the diagonal multiloop perturbation structure, whereas the LMI condition guarantees robustness against the broader norm-bounded full-block class. For $K_{\mathrm{NT}}^{\mathrm{ESS}}$, the reported certified values exceed the corresponding direct margins only by approximately $10^{-3}$ or less. This small numerical discrepancy is within the tolerances of the direct disk-margin computation and the LMI bisection procedure and is consistent with Remark~1. At the theoretical level, the certified quantity remains a sufficient full-block robustness bound and therefore satisfies the ordering established in \eqref{eq:direct_certified_ordering}.

\noindent The results also illustrate why the input and output side channels must be treated separately in the multivariable formulation. Although the teacher and $K_{\mathrm{NT}}^{\mathrm{BL}}$ yield essentially identical values on both sides in this particular case, the complete-replacement controllers exhibit distinct input and output side direct margins. For example, $K_{\mathrm{NN}}^{\mathrm{BL}}$ achieves direct teacher-referenced ratios of $87.32\%$ and $82.34\%$ at the input and output sides, respectively. The corresponding certified inherited fractions become $81.61\%$ and $81.36\%$. Thus, a single scalar robustness assessment associated with only one loop-breaking location would not fully characterize the multivariable robustness of the frozen neural controller. The teacher-referenced results further differentiate the four trained controllers. Under BL, $K_{\mathrm{NT}}^{\mathrm{BL}}$ retains approximately $94.1\%$ of the teacher margin on both perturbation sides, whereas $K_{\mathrm{NN}}^{\mathrm{BL}}$ achieves certified inherited fractions of $81.61\%$ and $81.36\%$. Under ESS, the corresponding component-level values are $60.84\%$ and $62.22\%$, compared with $55.61\%$ and $56.76\%$ for complete replacement. Hence, under both training schemes considered in this case study, the component-level neural replacement retains a larger fraction of the teacher robustness than the corresponding complete replacement. Likewise, the BL-trained controllers exhibit larger inherited fractions than their ESS counterparts. These observations describe the behavior of the evaluated configurations and should not be interpreted as general causal claims about either replacement scope or training strategy.

From the perspective of the proposed framework, the most important result is that the post-training certificate provides a common quantitative basis for comparing neural controllers whose architectures and learning procedures differ. The teacher-bounded ratios remain directly interpretable across both perturbation sides, while the comparison with the direct margins makes the conservatism introduced by the full-block relaxation explicit.

\subsection{Autonomous Nonlinear Performance}
\label{subsec:nonlinear_results}

\begin{figure}
\centering
\includegraphics[width=0.90\columnwidth]{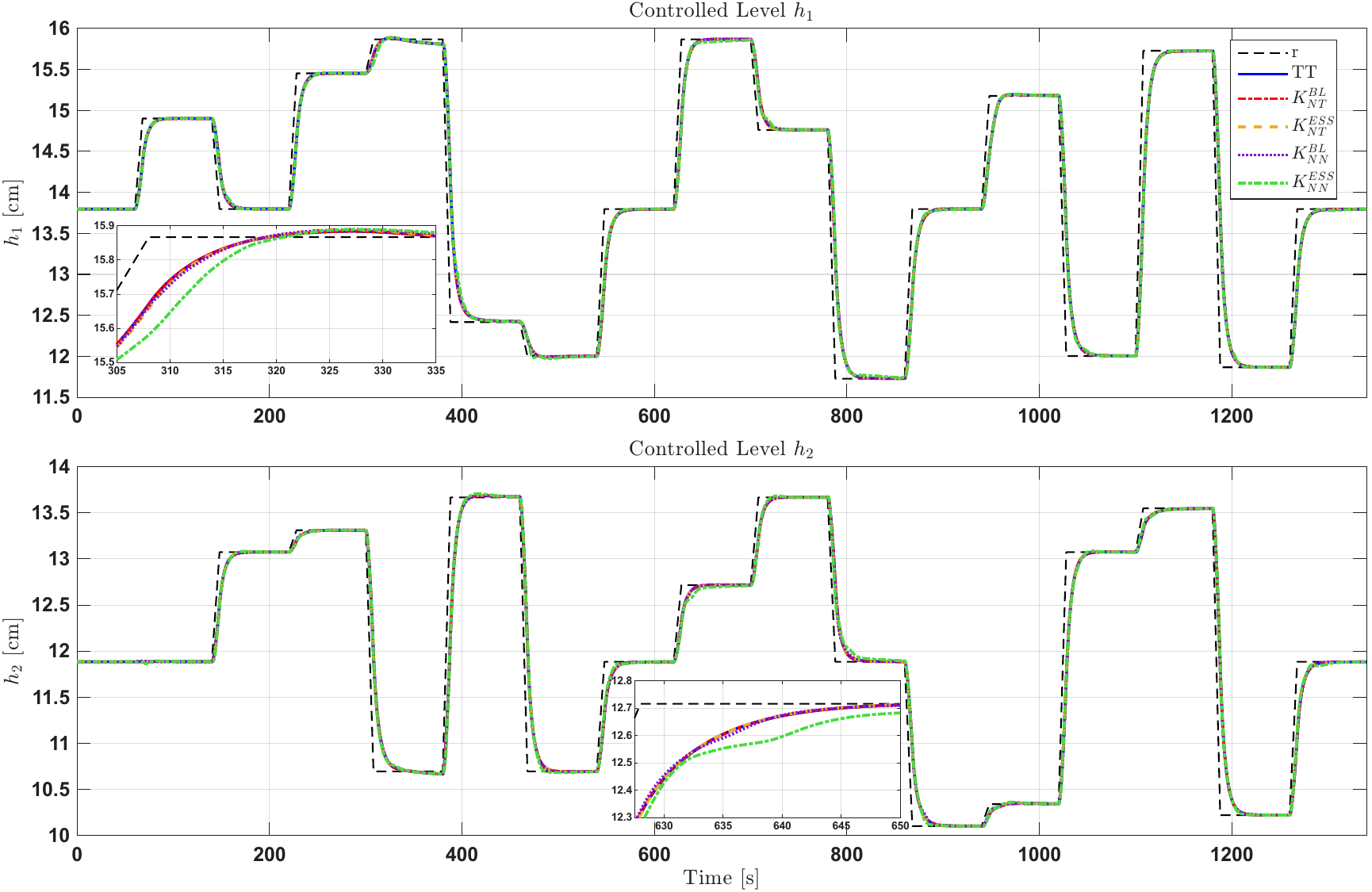}
\caption{Autonomous nonlinear level responses within the $\mathcal{G}_{15}$ validation envelope.}
\label{fig:levels_G15}
\end{figure}

The robustness differences reported above are next interpreted together with the autonomous nonlinear closed-loop behavior. Tables~\ref{tab:nonlinear_validation_local04} and~\ref{tab:nonlinear_validation_global15} summarize the validation results, while Figs.~\ref{fig:levels_L4} and \ref{fig:levels_G15} compare the structured teacher with the four deployed nonlinear neural controllers over the local and broader validation envelopes.

Within the local $\mathcal{L}_4$ envelope, all four neural controllers reproduce the teacher closed-loop behavior closely. The component-level controller $K_{\mathrm{NT}}^{\mathrm{BL}}$ provides virtually identical IAE, ISE, and peak tracking error, while $K_{\mathrm{NN}}^{\mathrm{BL}}$ also remains close despite approximating the complete composite control mapping. The ESS configurations exhibit moderately larger control variation, with $K_{\mathrm{NN}}^{\mathrm{ESS}}$ producing the largest values of both IAE and $TV_u$. Nevertheless, the level trajectories in Fig.~\ref{fig:levels_L4} remain closely clustered around the teacher response.
\begin{table}[!t]
\centering
\caption{Autonomous nonlinear closed-loop validation within $\pm4\%$ of the nominal operating point.}
\label{tab:nonlinear_validation_local04}
\footnotesize
\setlength{\tabcolsep}{3.0pt}
\renewcommand{\arraystretch}{1.08}
\resizebox{\columnwidth}{!}{%
\begin{tabular}{lccccc}
\hline
Controller & IAE & ISE & $\|e\|_{\infty}$ & $TV_u$ & Saturation [\%] \\
\hline
$K_{\mathrm{TT}}$ & 50.749 & 9.950 & 0.5055 & 198.28 & 0.000 \\
\hline
$K_{\mathrm{NT}}^{\mathrm{BL}}$ & 50.692 & 9.906 & 0.5039 & 200.81 & 0.000 \\
$K_{\mathrm{NT}}^{\mathrm{ESS}}$ & 51.672 & 10.140 & 0.4979 & 211.03 & 0.000 \\
$K_{\mathrm{NN}}^{\mathrm{BL}}$ & 51.146 & 9.934 & 0.5155 & 203.41 & 0.000 \\
$K_{\mathrm{NN}}^{\mathrm{ESS}}$ & 55.172 & 10.119 & 0.4763 & 227.12 & 0.000 \\
\hline
\end{tabular}%
}
\end{table}
The same qualitative behavior is maintained over the broader $\mathcal{G}_{15}$ trajectory. The BL controllers remain particularly close to the teacher, with IAE values of $295.783$ and $295.470$ for $K_{\mathrm{NT}}^{\mathrm{BL}}$ and $K_{\mathrm{NN}}^{\mathrm{BL}}$, respectively, compared with $296.036$ for $K_{\mathrm{TT}}$. The component-level ESS controller also remains close to the teacher, whereas $K_{\mathrm{NN}}^{\mathrm{ESS}}$ exhibits the largest IAE and control variation among the evaluated configurations. 

\begin{table}[!t]
\centering
\caption{Autonomous nonlinear closed-loop validation for excursions up to $\pm15\%$ of the nominal operating point.}
\label{tab:nonlinear_validation_global15}
\footnotesize
\setlength{\tabcolsep}{3.0pt}
\renewcommand{\arraystretch}{1.08}
\resizebox{\columnwidth}{!}{%
\begin{tabular}{lccccc}
\hline
Controller & IAE & ISE & $\|e\|_{\infty}$ & $TV_u$ & Saturation [\%] \\
\hline
$K_{\mathrm{TT}}$ & 296.036 & 218.004 & 1.8925 & 1101.31 & 2.392 \\
\hline
$K_{\mathrm{NT}}^{\mathrm{BL}}$ & 295.783 & 217.269 & 1.8882 & 1110.11 & 2.403 \\
$K_{\mathrm{NT}}^{\mathrm{ESS}}$ & 296.409 & 218.779 & 1.8968 & 1132.55 & 2.425 \\
$K_{\mathrm{NN}}^{\mathrm{BL}}$ & 295.470 & 215.942 & 1.8893 & 1122.29 & 2.388 \\
$K_{\mathrm{NN}}^{\mathrm{ESS}}$ & 303.632 & 217.221 & 1.8872 & 1210.75 & 2.597 \\
\hline
\end{tabular}%
}
\end{table}
The nonlinear results are particularly informative when viewed together with Table~\ref{tab:mimo_robustness_inheritance}. For example, the two BL controllers produce very similar tracking metrics over both validation envelopes, yet their certified inherited robustness differs by more than ten percentage points. Likewise, the relatively close nonlinear trajectories of the four neural controllers do not reproduce the ordering observed in the certified robustness fractions. The role of the nonlinear tests is therefore not to establish robustness, but to show that trajectory-level behavioral similarity and post-training robustness inheritance provide distinct information about the learned closed-loop.

\subsection{Local-Affine Consistency Region}
\label{subsec:local_affine_results}

Table~\ref{tab:local_affine_consistency} reports the diagnostics introduced in Section~\ref{subsec:validation_certification_protocol} to assess how representative the nominal frozen realization remains along the nonlinear validation trajectories.
\begin{table}[!t]
\centering
\caption{Local-affine representativeness diagnostics along the autonomous three-tank validation trajectories.}
\label{tab:local_affine_consistency}
\footnotesize
\setlength{\tabcolsep}{3.0pt}
\renewcommand{\arraystretch}{1.08}
\resizebox{\columnwidth}{!}{%
\begin{tabular}{lcccc|cccc}
\hline
& \multicolumn{4}{c}{$\mathcal{L}_{4}$} & \multicolumn{4}{c}{$\mathcal{G}_{15}$} \\
\cline{2-5}\cline{6-9}
Metric & $K_{\mathrm{NT}}^{\mathrm{BL}}$ & $K_{\mathrm{NT}}^{\mathrm{ESS}}$ & $K_{\mathrm{NN}}^{\mathrm{BL}}$ & $K_{\mathrm{NN}}^{\mathrm{ESS}}$ & $K_{\mathrm{NT}}^{\mathrm{BL}}$ & $K_{\mathrm{NT}}^{\mathrm{ESS}}$ & $K_{\mathrm{NN}}^{\mathrm{BL}}$ & $K_{\mathrm{NN}}^{\mathrm{ESS}}$ \\
\hline
$\mathrm{MNA}$ [\%] & 81.95 & 83.95 & 73.96 & 80.49 & 70.79 & 71.77 & 63.74 & 68.87 \\
$d_{\xi,95}^{\mathrm{std}}$ & 0.494 & 0.499 & 0.428 & 0.433 & 1.665 & 1.663 & 1.464 & 1.480 \\
$\varepsilon_{\mathrm{LA},95}$ [\%] & 0.69 & 4.53 & 1.69 & 8.14 & 2.35 & 18.14 & 4.97 & 26.38 \\
$\mathrm{NKNS}$ [$10^{-4}$\%] & 6.84 & 2.93 & 2.93 & 1.95 & 6.71 & 1.83 & 5.49 & 1.83 \\
\hline
\end{tabular}%
}
\end{table}
Within $\mathcal{L}_4$, the standardized regressor distance remains below $0.5$ at the $95$th percentile for all four controllers, while MNA ranges from approximately $74\%$ to $84\%$. The BL configurations exhibit the smallest local-affine discrepancies, with $\varepsilon_{\mathrm{LA},95}=0.69\%$ for $K_{\mathrm{NT}}^{\mathrm{BL}}$ and $1.69\%$ for $K_{\mathrm{NN}}^{\mathrm{BL}}$. These values indicate that the frozen input-output descriptions remain close to the deployed neural mappings along most of the local validation trajectory, even though the neuron-level activation patterns are not identical to the nominal pattern at every sample. As the operating envelope expands to $\mathcal{G}_{15}$, the regressors move farther from the prescribed operating condition and MNA decreases for every controller. The local-affine discrepancies increase accordingly, reaching $18.14\%$ for $K_{\mathrm{NT}}^{\mathrm{ESS}}$ and $26.38\%$ for $K_{\mathrm{NN}}^{\mathrm{ESS}}$. By contrast, the NKNS values remain negligible in both validation envelopes. The increased discrepancies are therefore not associated primarily with numerical proximity to LeakyReLU activation boundaries, but are consistent with the nonlinear trajectories visiting activation patterns different from the one used to construct the frozen realization.

\noindent These diagnostics are important for interpreting the scope of the robustness results. The certificate in Section~\ref{sec:certification} applies to the frozen local-affine controller at the prescribed operating regressor, the quantities in Table~\ref{tab:local_affine_consistency} provide empirical information about how representative that realization remains along selected nonlinear trajectories, but they do not extend the certificate to those trajectories or establish activation-cell containment. Accordingly, the margins in Table~\ref{tab:mimo_robustness_inheritance} should be interpreted as local post-training robustness guarantees for the frozen neural closed-loop rather than as global guarantees for the complete nonlinear neural controller. Taken together, the results support the distinction that motivates the proposed framework. The certification procedure provides explicit input and output side measures of teacher-referenced multivariable robustness, while the nonlinear and local-affine analyses characterize complementary aspects of the deployed controllers. In this case study, controllers with closely comparable nonlinear behavior exhibit substantially different certified inherited robustness fractions, demonstrating that trajectory-level agreement alone is not sufficient to characterize robustness inheritance after neural-controller replacement.

\section{Conclusions and Future Work}
\label{sec:Conclusions}

This work developed a post-training framework for certifying multivariable robustness inheritance in neural network controllers through input- and output-side multiloop balanced-disk channels and a teacher-referenced IQC/LMI certificate for frozen local-affine realizations. In the nonlinear three-tank study, similar autonomous closed-loop behavior did not imply comparable robustness inheritance: the component-level BL controller retained about $94.1\%$ of the teacher margins, complete replacement under BL about $81\%$, and the ESS configurations approximately $56$-$62\%$. In the present case, ESS was also associated with larger local-affine discrepancies, increased control activity, and lower inherited robustness. The comparison between direct and certified margins further quantified the conservatism introduced by the full-block uncertainty relaxation. Overall, the results show that trajectory-level agreement alone is insufficient to infer robustness preservation and motivate explicit post-training certification. Future work will extend the pointwise guarantee toward regional certificates across operating regions and activation patterns, while investigating more structured uncertainty descriptions to reduce conservatism.

\section*{Declaration of Interest Statement} The authors declare that they have no known competing financial interests or personal relationships that could have appeared to influence the work reported in this paper.

\section*{Acknowledgements} This work has received support from the Spanish Government under MICINN projects PID2024-156522OB-C33 and SMART-LEM PCI2023-145977-2 co-funded by European Union.


\bibliographystyle{elsarticle-num}
\bibliography{references}

\end{document}